\pdfoutput=1
\documentclass[aps,prl,twocolumn,superscriptaddress,nofootinbib,10pt]{revtex4-2}
\usepackage{amsmath,amssymb,amsthm,graphicx,bm}
\usepackage[colorlinks=true,allcolors=blue]{hyperref}
\newcommand{\C}{\mathcal{C}}
\newcommand{\E}{\mathbb{E}}
\newtheorem{theorem}{Theorem}
\newtheorem{proposition}{Proposition}

\begin{document}

\title{Rise and fall of complexity at thermal resolution}

\author{Yue Li}
\email{yueli@ntu.edu.sg}
\affiliation{Nanyang Technological University, 50 Nanyang Avenue, Singapore 639798}
\date{}

\begin{abstract}
Closed systems look complex at intermediate times while entropy grows. We define apparent complexity as the rate-distortion function of the coarse-grained state at thermal accuracy. In the coffee automaton (continuous-time or parallel) it vanishes at every time and grain, even under stirring. It arises when an instability amplifies thermal noise, rises at a noise-independent rate and, on the coarsest cells, saturates near $\log_2(1/\varepsilon)$ bits per coordinate. It falls to zero in Rayleigh-Taylor mixing and, in spinodal decomposition, to $\log_2(1/\varepsilon)$ bits per continuous parameter of the final state.
\end{abstract}

\maketitle

Cream poured on coffee is simple, the fully stirred mixture is simple, and the swirls in between are not, although entropy increases throughout. Carroll used this picture for the history of the Universe~\cite{Carroll2010}, and Aaronson, Carroll and Ouellette (ACO) made it a model, the coffee automaton~\cite{ACO2014}: particles of two species on a lattice start segregated and mix by random local moves. Its apparent complexity is the compressed size of a coarse-grained, thresholded snapshot, a computable stand-in for the Kolmogorov complexity of the macrostate~\cite{LiVitanyi,GellMannLloyd1996}. ACO reported a maximum for interacting particles, but soon withdrew it~\cite{ACOblog}: by a result of Liggett~\cite{Liggett2009} the interacting automaton does not become complex, and they attributed the maximum to thresholding. Two questions remain. Which smoothing and which accuracy define the quantity? Other measures show a rise and fall even for pure diffusion~\cite{Ruijgrok2026}, or a fall that appears or disappears with the resolution of the observation~\cite{Bagrov2020,Wang2024}. And which dynamics produce complexity at all?

Here we fix the measure, as a rate-distortion function at thermal accuracy, and identify the mechanism. The tools are those of $\varepsilon$-entropy~\cite{Kolmogorov1956}; what is new is that thermal noise fixes $\varepsilon$. For the coffee automaton we make the conclusion of Ref.~\cite{ACOblog} precise and extend it: complexity vanishes at every time and grain, under any prescribed stirring. Complexity is produced when the dynamics amplify thermal noise, most strongly through an instability. We derive its rate, saturation and decay, test them in fluctuating Rayleigh-Taylor mixing and spinodal decomposition, and show that its rise can be read off the structure factor of a single sample.

\emph{Definition.}---Let $X$ be the microstate, random through its microscopic initial condition and noise, and $Y=\pi(X)\in\mathbb{R}^m$ the coarse variables, averages of a density over $m$ cells of side $\ell$. Let $\theta_i$ be the variance of $Y_i$ in the local-equilibrium ensemble with the same mean field and the same slow collective coordinates, such as interface positions: the thermal noise floor of cell $i$. We measure the error of a description $\hat Y$ in units of that floor, $d(Y,\hat Y)=m^{-1}\sum_i(Y_i-\hat Y_i)^2/\theta_i$, and define
\begin{equation}
\C=\inf\bigl\{I(Y;\hat Y):\ \E\,d(Y,\hat Y)\le1\bigr\},
\label{eq:C}
\end{equation}
the rate-distortion function~\cite{CoverThomas} of the coarse state at unit distortion, in bits. Four properties, proved in the Supplemental Material (SM)~\cite{SM}, motivate this choice. (i) Every smoothing $f(X)$ that reproduces $Y$ to thermal accuracy has expected Kolmogorov complexity $\E K(f(X))\ge\C$, given its dither if it uses one. (ii) Some thermally accurate smoothing has entropy below $\C+\log_2(\C+1)+5$ given its dither~\cite{LiElGamal}, so the choices of smoothing, grey levels and compressor in Ref.~\cite{ACO2014} are optimized away, as in algorithmic rate-distortion theory~\cite{VereshchaginVitanyi,SowEleftheriadis}; related lossy measures are in Refs.~\cite{Scoville2010,DeMoss2025}. (iii) With $V=m^{-1}\sum_i{\rm Var}(Y_i)/\theta_i$, $\C=0$ if and only if $V\le1$, and at any distortion $D$ the rate obeys $\C(D)\le\frac m2\log_2^+(V/D)$. (iv) If $X$ is a function of microscopic data $\Xi$, then $I(f(X);\Xi)\ge\C$: the bits are information about microscopic data. Finer accuracy would record equilibrium noise, which is entropy; coarser accuracy would discard structure that the macroscopic dynamics resolves.

For Gaussian $Y$ whose covariance in thermal units has eigenvalues $\mu_i$,
\begin{equation}
\C=\frac12\sum_{i=1}^m\log_2^+\frac{\mu_i}{w},\qquad \frac1m\sum_{i=1}^m\min(\mu_i,w)=1,
\label{eq:wf}
\end{equation}
with $w=1$ if no mode is sub-thermal; for any $Y$ with the same covariance Eq.~\eqref{eq:wf} is an upper bound~\cite{CoverThomas}. A coarse mode whose spread is $A$ times thermal carries $\log_2A$ bits: $\C$ counts the macrostates, distinguishable at thermal precision, that one macroscopic preparation can produce.

\emph{The coffee automaton.}---At each step a pair of adjacent unlike particles is exchanged~\cite{ACO2014}; we choose the pair uniformly. This is the jump chain of the symmetric exclusion process (SEP)~\cite{Liggett1985,KipnisLandim}, observed at a random time. The mean density $\rho_t(x)$ of SEP obeys the lattice heat equation, and its local equilibrium is a product measure, so that $\theta_i=\ell^{-4}\sum_{x\in B_i}\rho_t(x)[1-\rho_t(x)]$ for a block $B_i$ of $\ell\times\ell$ sites.

\emph{Theorem 1.} For SEP started from any deterministic configuration, and for any chain that exchanges, independently and with prescribed probabilities, the sites of prescribed disjoint pairs, ${\rm Var}\,Y_i\le\theta_i$ for every block, every grain $\ell$ and every time. Hence $V(t)\le1$, $\C(t)=0$, and at every distortion $D$ the rate is at most $\frac m2\log_2^+(1/D)$, that of independent Gaussian thermal noise. The same holds for non-interacting walkers, and for all these models if the sites are in addition permuted at prescribed times by arbitrary prescribed bijections.

\begin{figure*}[t]
\includegraphics[width=\textwidth]{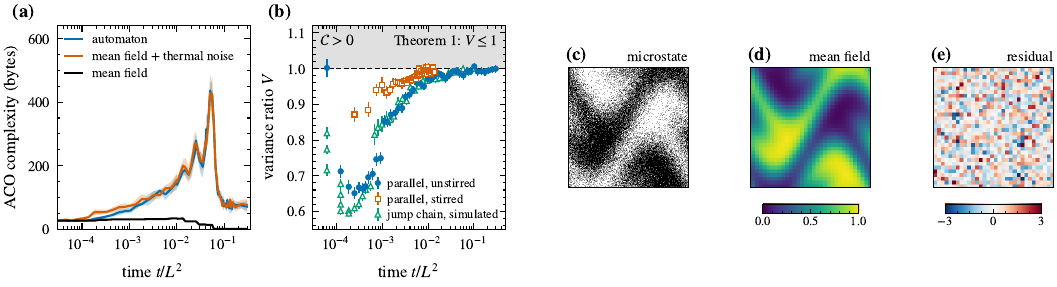}
\caption{\label{fig:aut}The coffee automaton produces no complexity at thermal resolution. (a) ACO's adjusted gzip measure ($L=256$, grain $8$) for the automaton (parallel exchanges), for its exact mean field plus independent Bernoulli noise, and for the mean field alone; bands $\pm2$ standard errors of 8 runs. (b) Mean block variance in thermal units, $V$: parallel chain, unstirred ($L=128$) and stirred by a prescribed lattice shear flow ($L=256$), against the exact mean field; ACO's jump chain ($L=128$) against the sample mean, at matched mean profiles; bars $\pm2$ standard errors. (c) Stirred microstate after four stirring periods, (d) its exact mean field on the $8\times8$ grain, and (e) the coarse-grained microstate minus (d), in thermal standard deviations.}
\end{figure*}

Liggett's inequality $\E[\eta(x)\eta(y)]\le\rho(x)\rho(y)$~\cite{Liggett1985} makes all covariances within a block non-positive; with stirring, one uses that exclusion dynamics, exchanges and permutations preserve the strong Rayleigh property and hence negative association~\cite{BBL2009}. The jump chain at a fixed number of steps is not covered, because mixtures of negatively associated laws need not be negatively associated~\cite{SM}; simulated directly, it stays at $V\le1$ within one standard error at all times and grains (largest value $1.002\pm0.003$) [Fig.~\ref{fig:aut}(b)]. Negative association also keeps single trajectories, with high probability, close to simple profiles computed from the mean field~\cite{SM,DubhashiRanjan1998}.

Figure~\ref{fig:aut}(a) makes the attribution of ACO's maximum quantitative: their pipeline, applied to the exact mean field plus independent Bernoulli noise, reproduces the rise and fall of the automaton to within $13\%$~\cite{SM}, while the mean field alone gives a flat line. The hump counts thermal fluctuations that straddle the grey-level thresholds. Under stirring [Figs.~\ref{fig:aut}(c)--\ref{fig:aut}(e)] the pattern can be as intricate as the protocol, but its bits are those of the protocol; what remains is structureless thermal noise.

The automaton fails for a structural reason: its macroscopic law is linear and stable, so thermal noise is never amplified; amplification needs a flow that depends on the state.

\emph{Weak-noise theory.}---Let macroscopic fields $u$ obey $du=F(u)\,dt+\varepsilon B\,dW_t$ with $u(0)=u_0+\varepsilon\xi$, the form of fluctuating hydrodynamics~\cite{LandauLifshitz,OrtizSengers} on a finite grid, where $\varepsilon^2$ is inversely proportional to the number of molecules per cell. To first order the deviation from the deterministic solution $\bar u(t)$ is $\varepsilon v(t)$, a Gaussian process with covariance
\begin{equation}
G_t=\Psi_{t,0}\Sigma_0\Psi_{t,0}^{\top}+\int_0^t\Psi_{t,s}BB^{\top}\Psi_{t,s}^{\top}\,ds,
\label{eq:gram}
\end{equation}
with $\Psi_{t,s}$ the tangent propagator along $\bar u$ and $\Sigma_0$ the covariance of $\xi$. For coarse variables $Y=Pu$ with thermal variances $\varepsilon^2\vartheta_i$ let $\Gamma_t=\vartheta^{-1/2}PG_tP^{\top}\vartheta^{-1/2}$.

\emph{Theorem 2.} For fixed $t$, $\lim_{\varepsilon\to0}\C_\varepsilon(t)$ is given by Eq.~\eqref{eq:wf} with $\mu_i$ the eigenvalues of $\Gamma_t$.

Three consequences follow. First, the limit does not depend on $\varepsilon$: the early growth of complexity belongs to the macroscopic dynamics alone. Second, stable dynamics that obey a fluctuation-dissipation relation and start from the equilibrium covariance have ${\rm tr}\,\Gamma_t=m$ and $\C=0$. Third, for modes amplified exponentially, $\mu_i\propto e^{2\sigma_it}$, and at fixed water level $w$,
\begin{equation}
\frac{d\C}{dt}=\frac1{\ln2}\sum_{\mu_i>w}\sigma_i ,
\label{eq:rate}
\end{equation}
the sum of the growth rates of the coarse modes that have emerged from the thermal floor. The same sum sets the rate-distortion function of unstable Gaussian processes~\cite{Gray1970,HashimotoArimoto1980} and the data rate needed to stabilize a linear system~\cite{NairEvans2004,TatikondaMitter2004}; here it is the rate at which unresolved fluctuations become resolved~\cite{Shaw1981,GaspardWang1993,Boffetta2002,Valadao2026}.

The linear description ends when the amplified noise becomes macroscopic, at $t_\varepsilon=\sigma^{-1}\ln(1/\varepsilon)$~\cite{Ruelle1979} (in turbulence it stays finite as $\varepsilon\to0$~\cite{Lorenz1969,Bandak2024}). Beyond it we assume, as in the scaling theory of the decay of unstable states~\cite{Suzuki1977,Haake1978}, that the law of the macroscopic fields at time $t_\varepsilon+s$ becomes independent of $\varepsilon$, and test this below. The thermal cell keeps shrinking with $\varepsilon$, and for a law with a density $\C$ approaches its Shannon lower bound~\cite{LinderZamir1994}, so that~\cite{SM}
\begin{equation}
\C_\varepsilon(t_\varepsilon+s)=p\,\log_2\frac1\varepsilon+c(s)+o(1),
\label{eq:scal}
\end{equation}
where $p$ is the number of fluctuating coarse coordinates ($p=m-1$ when the total is conserved), $c(s)=h(s)-\frac p2\log_2(2\pi e\,m/p)$, and $h(s)$ is their differential entropy in units of their thermal standard deviation at $\varepsilon=1$. If instead the state stays within thermal distance of a family of noise-free states with $d$ continuous parameters, $p$ is replaced by $d$, and by zero for a discrete family~\cite{SM}.

\begin{figure}[t]
\includegraphics[width=\columnwidth]{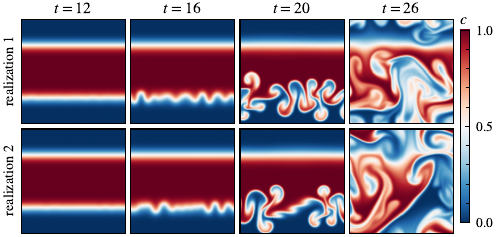}
\caption{\label{fig:fields}Fluctuating Rayleigh-Taylor mixing, $\varepsilon=10^{-6}$: two realizations that differ only in thermal noise. The noise is amplified by almost six orders of magnitude before the plumes become visible ($t\approx16$)~\cite{SM}; the realizations then diverge.}
\end{figure}

\emph{Fluctuating Rayleigh-Taylor mixing.}---The simplest flow that depends on the state is a heavy fluid above a light one~\cite{Chandrasekhar}, where thermal fluctuations are known to seed the instability~\cite{Kadau2004,Kadau2007}. The two-dimensional Boussinesq equations for the vorticity $\omega$ and the concentration $c$ of the heavy species read
\begin{equation}
\begin{aligned}
\partial_t\omega+\bm u\cdot\nabla\omega&=-g\,\partial_xc+\nu\nabla^2\omega,\\
\partial_tc+\bm u\cdot\nabla c&=\kappa\nabla^2c+\varepsilon\,\nabla\!\cdot\!\bigl(\sqrt{2\kappa}\,h\,\bm\eta\bigr),
\end{aligned}
\label{eq:rt}
\end{equation}
with $\bm\eta$ space-time white noise and $h$ the grid spacing, so that in equilibrium $c$ has variance $\varepsilon^2$ on each grid point and $\theta=\varepsilon^2/\ell^2$ for a cell of $\ell\times\ell$ points. The box is periodic with side $2\pi$, $g=1$, $\nu=\kappa=3\times10^{-3}$, and a slab $c=1$ of height $\pi$ lies in fluid with $c=0$; its lower interface is unstable, with maximal growth rate $1.33$, which falls to $0.90$ at $t=10$ as the interface diffuses. For each $\varepsilon=10^{-2},10^{-4},10^{-6},10^{-8}$ we integrate 64 realizations on $128^2$ points~\cite{SM} (Fig.~\ref{fig:fields}).

\begin{figure*}[t]
\includegraphics[width=\textwidth]{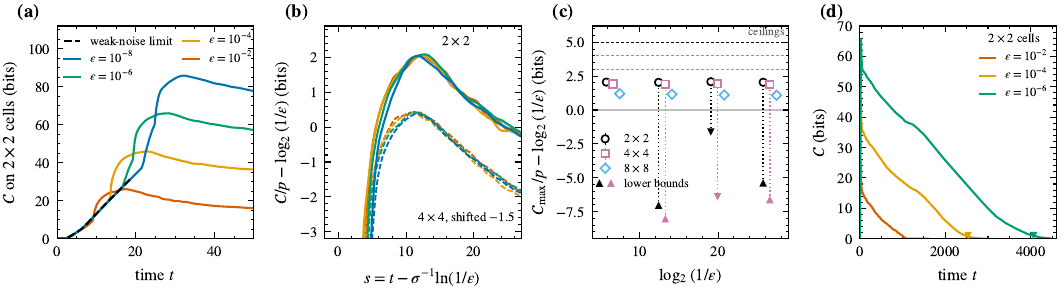}
\caption{\label{fig:laws}Rise, saturation and fall of complexity in fluctuating Rayleigh-Taylor mixing. (a) $\C(t)$ on $2\times2$ cells for four noise strengths; bands span the nearest-neighbor estimate of the Shannon bound and the Gaussian value. Dashed: weak-noise limit (Theorem~2), no adjustable parameter. (b) Scaling form, Eq.~\eqref{eq:scal}, with $\sigma=0.90$: histories of (a) (solid) and Gaussian values on $4\times4$ cells (dashed, shifted down by $1.5$ bits), per coordinate. (c) $c_n=\C_{\max}/p-\log_2(1/\varepsilon)$ for the Gaussian value (open symbols; bootstrap errors below symbol size) and lower bounds from conditional ensembles~\cite{SM} (triangles up: capped, verified on unused members; down: $\delta$-ensembles), joined by dotted lines. Short dashes: rigorous ceiling of each grid, from property (iii)~\cite{SM}. (d) Fall at three noise strengths; triangles: predicted crossings of one bit, from the run at $\varepsilon=10^{-2}$ and the delay $\ln(100)/\kappa$.}
\end{figure*}

\emph{Rise.}---On $2\times2$ cells ($p=3$) the Gaussian value~\eqref{eq:wf}, an upper bound, and a nearest-neighbor estimate of the Shannon lower bound differ by a median of $0.08$--$0.25$ bit~\cite{SM}; the estimate cannot resolve structure finer than the sample spacing. The four ensembles first follow a single curve [Fig.~\ref{fig:laws}(a)]: the limit of Theorem~2, computed from Eq.~\eqref{eq:gram} with no adjustable parameter. The weaker the noise, the longer they follow it, at $\varepsilon=10^{-8}$ to within $0.15$ bit up to $32$ bits; a nonlinear burst then carries $\C$ to saturation. On $32\times32$ cells the linear-response slope, $60$ bits per time unit, equals $(1/\ln2)\sum\sigma$ over the $96$ amplified directions, as Eq.~\eqref{eq:rate} states~\cite{SM}.

\emph{Peak.}---With $\sigma=0.90$, the growth rate of the fastest mode at $t=10$, the four histories collapse as Eq.~\eqref{eq:scal} predicts: from saturation onward ($9\le s\le23$) they differ by at most $0.22$ bit per coordinate (rms $0.14$), while their heights differ by $20$ bits per coordinate [Fig.~\ref{fig:laws}(b)]. The peaks on $2\times2$ cells obey $\C_{\max}=p\,[\log_2(1/\varepsilon)+c_n]$ with $c_2=2.06\pm0.02$ for the Gaussian value [Fig.~\ref{fig:laws}(c)], $2.08$ after correcting for the sampling bias of the covariance; on $4\times4$ cells ($p=15$) the corrected value gives $c_4\le1.96$~\cite{SM}. Ensembles whose members share all but a small part of their noise give lower bounds that assume nothing about the law, only a verified linear evolution: $c_2\ge-7.0$ and $c_4\ge-8.0$ for $\varepsilon=10^{-4}$ to $10^{-8}$~\cite{SM}. The brackets do not widen as $\log_2(1/\varepsilon)$ doubles, which establishes the leading term $p\log_2(1/\varepsilon)$, though not $c_n$.

\emph{Fall.}---After the peak the mixture homogenizes; what survives are the gravest modes, removed mainly by diffusion, and Eq.~\eqref{eq:rate} applies with the rates $-\kappa k^2$: in long runs at $\varepsilon=10^{-2}$, $10^{-4}$ and $10^{-6}$, $\C$ on $2\times2$ cells falls by $0.018$--$0.019$ bit per time unit for $220<t<520$, $5$--$12\%$ faster than $(\kappa/\ln2)(1+1+2)=0.0173$ for the three gravest modes, as residual flow still stirs it [Fig.~\ref{fig:laws}(d)]. In thermal units the variance of a gravest mode scales as $\varepsilon^{-2}$, so the end of the fall moves by $\ln(100)/\kappa=1535$ per factor of $100$ in $\varepsilon$: $\C$ falls below $3$, $2$ and $1$ bit later by $1464$--$1595$ from $10^{-4}$ to $10^{-6}$ (half-sample errors $70$--$104$; $4$--$6\%$ less from $10^{-2}$, where residual flow speeds up the fall), and then vanishes~\cite{SM}. Complexity is created at the rate of the instability and erased at the rate of the slowest diffusive mode, $\sigma/\kappa k_1^2\approx300$ times more slowly.

\begin{figure*}[t]
\includegraphics[width=\textwidth]{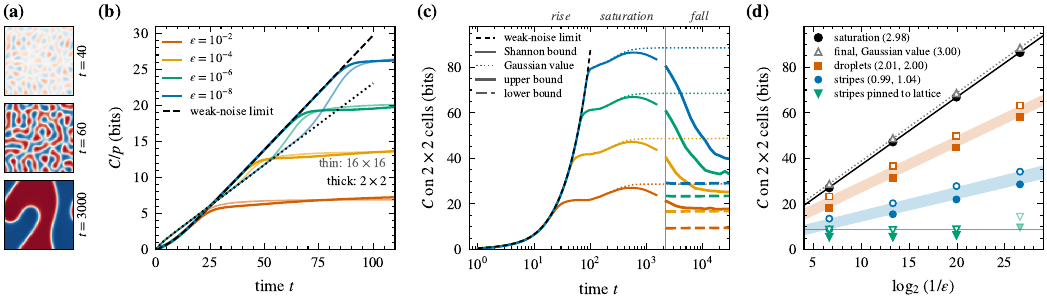}
\caption{\label{fig:spin}Spinodal decomposition (Cahn-Hilliard-Cook, 256 realizations per noise strength). (a) One realization at $\varepsilon=10^{-4}$ on $64^2$ points: amplified noise, saturation, coarsening. (b) $\C$ per fluctuating coordinate on $2\times2$ cells (thick) and $16\times16$ cells (thin), with the weak-noise limit of Theorem~2 (dashed, dotted), no adjustable parameter. (c) Box of side 32, grid spacing $1/2$: history of $\C$ on $2\times2$ cells (colors as in (b)), with the Shannon bound up to $t=1500$, the Gaussian value, the weak-noise limit and, from $t=2200$ (vertical line), bounds given the morphology. (d) $\C$ on $2\times2$ cells against $\log_2(1/\varepsilon)$ at saturation (Shannon bound) and at $t=3\times10^4$: Gaussian value of all realizations; lower (filled) and upper (open) bounds given the morphology on a grid of spacing $1/2$, with bands between their fits; axial stripes pinned on the unit grid (faded: pinning not complete). Least-squares slopes in parentheses.}
\end{figure*}

\emph{Spinodal decomposition.}---The laws carry over to an instability of a conserved order parameter that breaks a symmetry. We integrate the Cahn-Hilliard-Cook equation~\cite{CahnHilliard1958,Cook1970}, $\partial_t\phi=\nabla^2(\phi^3-\phi-\nabla^2\phi)+\varepsilon\sqrt2\,\nabla\cdot\bm\eta$, after a critical quench to $\phi=0$ [Fig.~\ref{fig:spin}(a)], with $\theta=\varepsilon^2/\ell^2$ as above, a convention that fixes only an additive constant per coordinate~\cite{SM}. On every grid from $2\times2$ to $16\times16$ cells the ensembles follow the weak-noise limit to within $0.4$ bit per coordinate until they leave it, about $23$ time units later per factor of $100$ in $\varepsilon$ ($16$ on $16\times16$ cells) [Fig.~\ref{fig:spin}(b)]. Throughout coarsening, the Gaussian value of $\C/p-\log_2(1/\varepsilon)$ is then the same function of time for all four noise strengths, to within $0.14$ bit (rms) on $2\times2$ cells and $0.02$ bit on $16\times16$ cells~\cite{SM}.

The rise is measurable. In a homogeneous system the coarse Fourier modes $q$ are uncorrelated, with $\mu_q=\sum_{\bm k\equiv q}|h_\ell(\bm k)|^2S(\bm k)/S_\theta$ for cell filter $h_\ell$, structure factor $S$ and its thermal level $S_\theta$, so Eq.~\eqref{eq:wf} is a functional of $S$. The radially averaged $S(k)$ of one sample of $256^2$ points gives the Gaussian value of the 256-member ensemble of $64^2$ boxes to within $1.1\%$ for $20\le t\le140$, on all grids and noise strengths~\cite{SM}: scattering on a single sample measures the rise of $\C$, and bounds $\C$ from above once the law is no longer Gaussian.

The end of coarsening tests the theory beyond any Gaussian description. On the periodic square the final state is a set of straight stripes or one droplet at a random position: the amplified noise is frozen into a few collective coordinates, frozen accidents in the sense of Gell-Mann~\cite{GellMann1994}. For a family of final states with $d$ continuous parameters, $\C=d\log_2(1/\varepsilon)+O(1)$~\cite{SM}; on $2\times2$ cells $d=1$ for most stripes, whose position enters one contrast, $d=0$ for stripes with $(1,2)$ or $(2,1)$ windings, whose position enters none, and $d=2$ for droplets. In a box of side $32$, on a grid of spacing $1/2$ that does not pin interfaces, we bound $\C$ given the morphology from below by the Shannon bound of the collective coordinates and from above by an explicit code~\cite{SM}. At $t=3\times10^4$ the two bounds grow by $0.99$ and $1.04$ bit per bit of $\log_2(1/\varepsilon)$ for stripes with $d=1$ ($73\%$ of realizations) and by $2.01$ and $2.00$ for droplets ($17\%$), with half-sample errors below $0.05$, while the Gaussian value grows by $3.00$, as at saturation [Fig.~\ref{fig:spin}(d)]. On $4\times4$ and $8\times8$ cells the lower bound follows from the $2\times2$ analysis, so the test is the upper bound: where the Gaussian value grows by $15.0$ and $62.6$, the upper slopes are $0.97$--$1.07$ for stripes and $1.98$--$2.00$ for droplets (half-sample errors $\le0.10$). On the unit grid, which pins axial stripes and so removes their parameter, their upper bound stays at $8.5$--$8.8$ bits from $\varepsilon=10^{-2}$ to $10^{-6}$.

Relaxation sets the duration of the fall [Fig.~\ref{fig:spin}(c)]: by $t\approx2000$ the morphology of $94$--$97\%$ of realizations is fixed, but macroscopic undulations of the interfaces remain. While the morphology is fixed, Eq.~\eqref{eq:rate} with their noise-free relaxation rates $-\omega_i$ predicts the falls of the upper bounds, up to $43$ bits, to within one bit~\cite{SM}. In all, $\C$ falls by at least $9.3$, $22.0$, $33.9$ and $46.7$ bits for $\varepsilon=10^{-2}$ to $10^{-8}$.

\emph{Discussion.}---Apparent complexity at thermal resolution is information about microscopic noise that the dynamics have amplified to macroscopic size and that relaxation has not erased. The height is set by the noise through its logarithm: a coarse degree of freedom that the dynamics randomizes holds about $\frac12\log_2N$ bits when a cell contains $N$ molecules, some $30$ bits for a cubic millimeter of water.

Kolmogorov complexity cannot grow under deterministic computable dynamics by more than the logarithm of the time~\cite{LiVitanyi}, so patterns that look complex are usually credited to resource-bounded compression~\cite{ACO2014,Finzi2026} or depth~\cite{Bennett1988}. Here the bits are genuinely random, supplied by the bath and selected by the instability; and unlike observational~\cite{Safranek2019} and physical~\cite{Zurek1989} entropies, which track the growth of entropy, $\C$ discounts the thermal floor and so rises and falls. Amplification need not be an instability: in real mixtures velocity fluctuations make concentration fluctuations giant even in free diffusion~\cite{VailatiGiglio1997,OrtizSengers}, so by the structure-factor form of Eq.~\eqref{eq:wf} the complexity of diffusing cream is small but nonzero, and measurable by light scattering.

The limitations are those of the examples: two-dimensional flow at moderate Reynolds number, noise on the concentration only, and $\C$ known exactly only in the weak-noise limit, elsewhere bracketed or bounded above, most tightly on $2\times2$ cells. Moreover $\C$ counts amplified randomness, organized or not; measures that separate structure from randomness~\cite{CrutchfieldYoung1989,GellMannLloyd1996} could adopt the same thermal accuracy. The accounting applies to any instability that selects among macroscopic outcomes, from pattern formation to gravitational clustering, where it assigns the complexity of structure in the Universe~\cite{Carroll2010} to amplified primordial fluctuations.

\let\SMaddcontentsline\addcontentsline\renewcommand{\addcontentsline}[3]{}
\begin{acknowledgments}
The author thanks the AI models Astra (GPT), Opus (Claude), Neon (Gemini), DeepSeek and Kimi for discussions that provided ideas and help. This work received no specific funding. The author declares no competing interests.

\emph{Use of artificial intelligence.}---The author used large language models (Claude, Anthropic; GPT, OpenAI; Gemini, Google; Kimi, Moonshot AI) to assist with writing, editing and checking the manuscript and with the development and refinement of the Python code used for simulations, data processing, analysis and figures. The author takes full responsibility for the scientific content and integrity of this work.

\emph{Code and data availability.}---The code that runs every simulation and analysis and draws every figure, with the reduced data it produces, will be made public on acceptance of the journal version of this article, as ancillary files of this arXiv record and in a repository that assigns a permanent identifier (Zenodo).
\end{acknowledgments}

\clearpage
\onecolumngrid
\let\addcontentsline\SMaddcontentsline
\setcounter{equation}{0}\setcounter{figure}{0}\setcounter{table}{0}\setcounter{section}{0}
\renewcommand{\theequation}{S\arabic{equation}}\renewcommand{\thefigure}{S\arabic{figure}}
\renewcommand{\thetable}{S\arabic{table}}\renewcommand{\thesection}{S\arabic{section}}
\renewcommand{\theHequation}{S\arabic{equation}}\renewcommand{\theHfigure}{S\arabic{figure}}
\renewcommand{\theHtable}{S\arabic{table}}\renewcommand{\theHsection}{S\arabic{section}}
\setcounter{secnumdepth}{1}
\begin{center}
{\large\bfseries Supplemental Material}\\[4pt]
for ``Rise and fall of complexity at thermal resolution''\\[2pt]
Yue Li
\end{center}
\tableofcontents

\medskip
\noindent\emph{Correspondence with the main text.} Properties (i)--(iv) of the Letter are parts (a)--(d) of Proposition~\ref{S-prop:basic}. Theorem~1 of the Letter combines Theorems~\ref{S-thm:zero} and \ref{S-thm:stir}; the trajectory-wise statement quoted after it is Theorem~\ref{S-thm:uniform}. Theorem~2 of the Letter is Theorem~\ref{S-thm:weak}, and the scaling form, Eq.~\eqref{eq:scal} of the Letter, is Proposition~\ref{S-prop:scal}. The direct simulation of ACO's jump chain is in Sec.~\ref{S-sm:autnum}, the verification protocol for the lower bounds in Sec.~\ref{S-sm:est}, and the spinodal-decomposition ensembles of Fig.~\ref{fig:spin} of the Letter in Sec.~\ref{S-sm:chc}.

\medskip
\noindent\emph{Code.} The simulation, analysis and plotting code and the reduced data will be released with the journal version of this article (see Code and data availability at the end of the Letter); they regenerate every number, table and figure of the Letter and of this Supplemental Material, and file names such as \texttt{chc/cfloor.py} below refer to that release. The numerical results were checked against the analytic results derived here, Theorems~\ref{S-thm:zero} and \ref{S-thm:weak} and Eq.~\eqref{S-eq:sk}, and against independent estimators (Sec.~\ref{S-sm:est}).

\section{Definition and basic properties}\label{S-sm:def}
Let $X$ be the random microstate at a fixed time, $\pi$ the coarse-graining map and $Y=\pi(X)\in\mathbb{R}^m$ the coarse variables ($m=n^2$ cells of side $\ell$). Let $\theta_i>0$ be the variance of $Y_i$ in the local-equilibrium (thermal) ensemble with the same mean field and the same slow collective coordinates, and measure reproduction errors in thermal units,
\begin{equation}
d(y,\hat y)=\frac1m\sum_{i=1}^m\frac{(y_i-\hat y_i)^2}{\theta_i}. \label{S-eq:dist}
\end{equation}
A \emph{smoothing} is a map $f(X,W)$ with values in $\mathbb{R}^m$, where $W$ is auxiliary randomness (a dither) independent of $X$; deterministic smoothings are the special case of a trivial $W$. It is \emph{thermally accurate} if $\mathbb{E}\,d(Y,f(X,W))\le1$. The apparent complexity at thermal resolution is the rate--distortion function of $Y$ at unit distortion,
\begin{equation}
\mathcal{C}=R_Y(1),\qquad R_Y(D)=\inf\bigl\{I(Y;\hat Y):\ \mathbb{E}\,d(Y,\hat Y)\le D\bigr\}, \label{S-eq:C}
\end{equation}
the infimum being over all joint laws of $(Y,\hat Y)$ with the given law of $Y$. We write $V=m^{-1}\sum_i{\rm Var}(Y_i)/\theta_i$ for the mean variance of the coarse cells in thermal units. $K(\cdot\,|\,w)$ denotes prefix Kolmogorov complexity given $w$ and all logarithms are to base 2.

\begin{proposition}\label{S-prop:basic}
(a) For every thermally accurate smoothing, $\mathbb{E}\,K\bigl(f(X,W)\,|\,W\bigr)\ \ge\ H\bigl(f(X,W)\,|\,W\bigr)\ \ge\ \mathcal{C}$.

(b) If $\mathcal{C}<\infty$, then for every $\eta>0$ there is a thermally accurate smoothing with $H(f(X,W)\,|\,W)\le \mathcal{C}+\log(\mathcal{C}+\eta+1)+4+\eta$.

(c) $R_Y(D)=0$ if and only if $V\le D$; in general $R_Y(D)\le\frac m2\log^+(V/D)$, the rate--distortion function of $m$ independent Gaussian cells of variance $V$ in thermal units. In particular $\mathcal{C}=0$ if and only if $V\le1$, and $\mathcal{C}\le\frac m2\log^+V$.

(d) If $X$ is a function of microscopic data $\Xi$ (initial microstate and microscopic noise), every thermally accurate smoothing satisfies $I\bigl(f(X,W);\Xi\,|\,W\bigr)\ge\mathcal{C}$.
\end{proposition}

\begin{proof}
(a) For fixed $w$ the numbers $K(z|w)$ are the lengths of a prefix code, hence $\sum_z p(z|w)K(z|w)\ge H(f(X,w))$ by the noiseless coding theorem; average over $w$. (If $f$ is not discrete-valued both sides are infinite.) With $\hat Y=f(X,W)$, $H(\hat Y|W)\ge I(Y;\hat Y|W)=I(Y;\hat Y,W)\ge I(Y;\hat Y)\ge R_Y(1)$, where we used $I(Y;W)=0$ and that the joint law of $(Y,\hat Y)$ is admissible in \eqref{S-eq:C}.

(b) Choose a test channel $P_{\hat Y|Y}$ with $\mathbb{E}\,d\le1$ and $I(Y;\hat Y)\le\mathcal{C}+\eta$. By the strong functional representation lemma \cite{LiElGamal} there are a random variable $W$ independent of $Y$ and a function $g$ such that $\hat Y=g(Y,W)$ and $H(\hat Y|W)\le I(Y;\hat Y)+\log(I(Y;\hat Y)+1)+4$. Take $f(x,w)=g(\pi(x),w)$.

(c) $R_Y(D)=0$ iff some $\hat Y$ independent of $Y$ has $\mathbb{E}\,d(Y,\hat Y)\le D$; the best such choice is the constant $\hat Y=\mathbb{E}Y$, with distortion $V$. For $V>D$ use the test channel $\hat Y=\mathbb{E}Y+a(Y-\mathbb{E}Y)+Z$ with $a=1-D/V$ and $Z$ independent Gaussian with independent components of variances $aD\theta_i$. Its distortion is $(1-a)^2V+aD=D$. For a fixed input covariance the mutual information over an additive Gaussian channel is largest for Gaussian input, so $I(Y;\hat Y)\le\frac12\sum_i\log(1+a\lambda_i/D)$, where $\lambda_i$ are the eigenvalues of the covariance of $Y$ in thermal units, ${\rm tr}\lambda=mV$. By concavity $\frac12\sum_i\log(1+a\lambda_i/D)\le\frac m2\log(1+aV/D)=\frac m2\log(V/D)$.

(d) Given $W$, $\hat Y=f(X,W)$ is a function of $\Xi$, so $I(\hat Y;\Xi|W)=H(\hat Y|W)$; apply (a).
\end{proof}

Part (c) shows that unit distortion is not a knife edge: a law whose cells are, on average, no more variable than thermal noise is at every accuracy $D$ no more complex than independent Gaussian thermal noise, $R_Y(D)\le\frac m2\log^+(1/D)$. Parts (a) and (b) say that $\mathcal{C}$ is, up to a logarithmic term, the smallest description length of any smoothed version of the state that is accurate to thermal precision, which removes the freedom in the choice of smoothing function left open in Ref.~\cite{ACO2014}. Part (d) is the physical content: these bits are information about the microscopic initial condition and noise. When $\mathcal{C}=0$ the mean field $\mathbb{E}Y$ is itself a thermally accurate description, and its own complexity is that of the macroscopic law, $K(\mathbb{E}Y_t)\le K(t)+O(1)$ for a fixed computable dynamics.

\paragraph*{The floor.} Local equilibrium is established inside a cell on the cell's own relaxation time. Variables that relax more slowly are not equilibrated when the state is observed, and they are held fixed in the reference ensemble that defines $\theta_i$: the mean density profile and slow collective coordinates such as the positions of interfaces. The information they carry therefore counts as structure; on the final states of spinodal decomposition it is essentially all of $\C$ (Sec.~\ref{S-sm:chc}). For the exclusion process $\theta_i$ is the variance of the cell density in the product measure with the mean profile (Sec.~\ref{S-sm:aut}). For the fluctuating fields we use the floor of the linear reference dynamics, $\theta=\varepsilon^2/\ell^2$ for cells of $\ell\times\ell$ grid points. Inside a separated phase of the Cahn--Hilliard--Cook model the exact floor is lower: the equilibrium structure factor is divided by $f''(\pm1)+k^2=2+k^2$, which for the coarse Fourier modes of our cells gives factors $c_q$ that do not depend on $\varepsilon$, between $2.02$ and $c_{\max}=2.4$, $2.9$, $4.2$ and $8.7$ on $2\times2$, $4\times4$, $8\times8$ and $16\times16$ cells, in both boxes used (Sec.~\ref{S-sm:chc}; \texttt{chc/cfloor.py}). For squared error and any law, $R(D/c)\le R(D)+\frac m2\log_2c$: describe the error of an optimal code at distortion $D$, mode by mode, to a fraction $1/c$ of its variance, which costs at most $\frac m2\log_2c$ bits because the Gaussian law is the hardest to describe at given covariance. With $2\le c_q\le c_{\max}$ the exact floor therefore raises $\C$ by at least zero and at most $\frac m2\log_2c_{\max}$, i.e.\ by at most $0.6$--$1.6$ bit per cell, uniformly in $\varepsilon$, and leaves the slopes in $\log_2(1/\varepsilon)$ unchanged. The linear-reference floor thus never overstates $\C$ relative to the exact floor, and understates it by at most this amount.

For a Gaussian $Y$ whose covariance in thermal units has eigenvalues $\mu_1,\dots,\mu_m$, Eq.~\eqref{S-eq:C} is given by reverse water-filling \cite{CoverThomas},
\begin{equation}
\mathcal{C}=\frac12\sum_{i=1}^m\log^+\frac{\mu_i}{w},\qquad \frac1m\sum_{i=1}^m\min(\mu_i,w)=1, \label{S-eq:wf}
\end{equation}
with $\mathcal{C}=0$ if $\sum_i\mu_i\le m$. If no mode is sub-thermal ($\mu_i\ge1$ for all $i$) then $w=1$. For a non-Gaussian $Y$ with the same covariance the right-hand side of \eqref{S-eq:wf} is an upper bound on $\mathcal{C}$ \cite{CoverThomas}.

A lower bound is obtained by conditioning. For any random variable $H$,
\begin{equation}
\mathcal{C}=R_Y(1)\ \ge\ R_{Y|H}(1)=\inf\bigl\{I(Y;\hat Y\,|\,H):\ \mathbb{E}\,d(Y,\hat Y)\le1\bigr\}, \label{S-eq:cond}
\end{equation}
because for a channel $P_{\hat Y|Y}$ one has $I(Y;\hat Y)=I(Y,H;\hat Y)\ge I(Y;\hat Y|H)$. In Sec.~\ref{S-sm:est} we take for $H$ a part of the microscopic noise, which turns \eqref{S-eq:cond} into a computable lower bound.

\section{The coffee automaton}\label{S-sm:aut}
\subsection{Setting}
Let $\Lambda$ be the $L\times L$ grid with a fixed set $\mathcal{B}$ of nearest-neighbour bonds, $|\mathcal{B}|\le2L^2$ (periodic or with walls), and $\eta\in\{0,1\}^\Lambda$ a configuration (1 = cream). In the interacting automaton of Ref.~\cite{ACO2014} one of the bonds whose two sites currently differ is chosen at each step and its two particles are exchanged; Ref.~\cite{ACO2014} does not specify the choice, and we take it uniform; $\eta_0$ is the segregated configuration. Let $(\zeta_t)_{t\ge0}$ be the symmetric exclusion (stirring) process with $\zeta_0=\eta_0$, in which every bond carries an independent rate-one Poisson clock and exchanges the values at its end points when it rings. Rings on bonds whose end points agree do nothing, and among the others the next to ring is uniform; hence the sequence of distinct configurations visited by $\zeta$ has the law of $(\eta_s)_{s\ge0}$: the automaton is the jump chain of $\zeta$.

The mean field $\rho_t(x)=\mathbb{E}\zeta_t(x)$ solves the lattice heat equation $\dot\rho_t(x)=\sum_{y\sim x}[\rho_t(y)-\rho_t(x)]$. For a block $B_i$ of $\ell\times\ell$ sites let $Y_i(\eta)=\ell^{-2}\sum_{x\in B_i}\eta(x)$, $\bar\rho_t(i)=\ell^{-2}\sum_{x\in B_i}\rho_t(x)$, and let
\begin{equation}
\theta_i(t)=\ell^{-4}\sum_{x\in B_i}\rho_t(x)[1-\rho_t(x)]
\end{equation}
be the variance of $Y_i$ in the product (local-equilibrium) measure with marginals $\rho_t$.

We use two classical facts. (i) \emph{Liggett's inequality} \cite{Liggett1985}: for the symmetric exclusion process started from a deterministic configuration, $\mathbb{E}[\zeta_t(x)\zeta_t(y)]\le\rho_t(x)\rho_t(y)$ for $x\ne y$. (ii) \emph{Negative association} \cite{BBL2009}: the law of $\zeta_t$ is strongly Rayleigh, hence negatively associated, for every $t$; this persists if, at prescribed times, the sites are permuted by prescribed bijections of $\Lambda$, and if the bond rates are prescribed functions of time, since each of these operations preserves the strong Rayleigh property. For negatively associated $\{0,1\}$ variables the Chernoff--Hoeffding bounds for independent variables hold \cite{DubhashiRanjan1998}: for a sum $S$ of $k$ of them, $\mathbb{P}(|S-\mathbb{E}S|\ge a)\le2e^{-2a^2/k}$.

\subsection{Zero complexity at thermal resolution}
\begin{theorem}\label{S-thm:zero}
Let $\zeta_t$ be the symmetric exclusion process (the continuous-time interacting automaton) started from any deterministic configuration, or a discrete-time chain that at each step exchanges, independently and with prescribed probabilities, the end points of each bond of a prescribed set of disjoint bonds. For every grain $\ell$ and every time,
\begin{equation}
{\rm Var}\,Y_i(\zeta_t)\le\theta_i(t)\ \ \text{for every cell } i ,\qquad\text{hence } V(t)\le1,\ \ \mathcal{C}(t)=0,\ \ R_{Y(\zeta_t)}(D)\le\tfrac m2\log^+(1/D)\ \text{for all } D>0 .
\end{equation}
The mean field $\bar\rho_t$ is a thermally accurate description, and it is a computable function of $(L,\ell,t)$ and $\eta_0$.
\end{theorem}
\begin{proof}
$\ell^4\,{\rm Var}\,Y_i=\sum_{x\in B_i}\rho_t(x)[1-\rho_t(x)]+\sum_{x\ne y\in B_i}{\rm Cov}(\zeta_t(x),\zeta_t(y))\le\ell^4\theta_i(t)$ by (i). For the discrete chain, a Dirac measure is strongly Rayleigh, and so is $(1-q)\mu+q\,\mu\circ\tau_b$ for a strongly Rayleigh $\mu$ and the transposition $\tau_b$ of the end points of a bond $b$. Indeed, exchange on the single bond $b$ at rate one for a time $t$ applies $\tau_b$ if the clock rings an odd number of times, with probability $(1-e^{-2t})/2$, so for $q<1/2$ the map is this one-bond exclusion semigroup at $t=-\frac12\ln(1-2q)$, which preserves the strong Rayleigh property \cite{BBL2009}; for $q>1/2$ apply the same argument to $\mu\circ\tau_b$, which is strongly Rayleigh because permutations of the sites preserve the property, with $1-q$ in place of $q$; $q=1/2$ follows by continuity, since weak limits of strongly Rayleigh measures are strongly Rayleigh. Exchanges on disjoint bonds commute and are independent, so every step preserves the property, and by induction over the steps the law at every time is strongly Rayleigh; negative association then gives the non-positive covariances. Then use Proposition~\ref{S-prop:basic}(c).
\end{proof}
The chains of exchanges on disjoint bonds include the parallel update used in our simulations (Sec.~\ref{S-sm:autnum}). The jump chain at a fixed number of steps is not covered. It observes $\zeta$ at the time of its $n$-th effective exchange, which depends on the path, and even a mixture of negatively associated laws with weights independent of the path need not be negatively associated: the covariance of a mixture is the mean covariance of its components plus the covariance of their means, and the latter can be positive and is not controlled by the argument above. On a path of four sites started from $1100$, two steps of the jump chain give the configurations $0110$, $1100$ and $1001$ with probability $1/3$ each, so that ${\rm Cov}(\eta(1),\eta(4))=1/3-(2/3)(1/3)=1/9>0$. We therefore test the jump chain numerically (Sec.~\ref{S-sm:autnum}); the variances measured there include all of these terms. Trajectory-wise statements, such as Theorem~\ref{S-thm:uniform} below, transfer to the jump chain without loss, because every configuration it visits is visited by $\zeta$.
The same holds for the non-interacting automaton of Ref.~\cite{ACO2014} (independent walkers, multiple occupancy): the number of walkers in a block is a sum of independent indicators, so its variance is at most its mean, which is the thermal (Poisson) variance of an ideal lattice gas. The two models therefore do not differ: neither produces complexity at thermal resolution.

\subsection{A bound that is uniform in time, for the discrete-time automaton}
Theorem~\ref{S-thm:zero} concerns the ensemble at a fixed time. The next statement is trajectory-wise and covers every configuration the discrete-time automaton visits. It has the form of the statement sketched in Ref.~\cite{ACO2014} for the non-interacting model, which holds with high probability at each fixed time; ours holds simultaneously for all times up to $L^6$ steps. For $\delta>0$ let
\begin{equation}
K_\delta(y)=\min\bigl\{K(\hat y):\ \max_i|\hat y_i-y_i|\le\delta\bigr\}
\end{equation}
be the complexity of the simplest image that agrees with the coarse-grained state $y$ to within $\delta$ in every cell.

\begin{theorem}\label{S-thm:uniform}
Let $L=n\ell\ge2$ and $\delta_L=\ell^{-1}\sqrt{11\ln L+3}$. With probability at least $1-3L^{-2}$, simultaneously for all steps $s\le L^6$ of the interacting automaton started from the segregated configuration,
\begin{equation}
\max_i\bigl|Y_i(\eta_s)-\bar\rho_{t}(i)\bigr|\le\delta_L\ \text{ for some } t\ge0,\qquad\text{and}\qquad K_{2\delta_L}\bigl(Y(\eta_s)\bigr)\le5\log L+O(\log\log L).
\end{equation}
\end{theorem}
\begin{proof}
Let $S=L^6$, $T=2S+8\ln L\le3L^6$, $M=|\mathcal{B}|\le2L^2$, and let $\tau_S$ be the time of the $S$th jump of $\zeta$. The holding times of $\zeta$ are exponential with rate at least one, so $\tau_S$ is stochastically dominated by a Gamma$(S,1)$ variable and $\mathbb{P}(\tau_S>T)\le2^Se^{-T/2}\le L^{-4}$.
Let $\Delta=(TM^2L^2)^{-1}$, $t_j=j\Delta$, $J=\lceil T/\Delta\rceil\le37L^{18}$. The probability that two or more clocks ring in some interval $(t_j,t_{j+1}]$, $j<J$, is at most $J(M\Delta)^2/2\le L^{-2}$. Off this event every configuration visited before time $T$ equals $\zeta_{t_j}$ for some $j\le J$.
By (ii), for each $j$ and each block, $\mathbb{P}(|Y_i(\zeta_{t_j})-\bar\rho_{t_j}(i)|\ge\delta_L)\le2\exp(-2\delta_L^2\ell^2)$, and the union over $n^2\le L^2$ blocks and $J+1$ times is at most $76L^{20}e^{-22\ln L-6}\le L^{-2}$. This proves the first claim.
For the second, $|\partial_t\bar\rho_t(i)|\le4$, and $\max_x|\rho_t(x)-\rho_\infty|\le\delta_L/8$ for $t\ge T_\ast=O(L^2\log L)$ by the spectral gap of the walk, where $\rho_\infty$ is the uniform density. Consider the profiles $\bar\rho_{k\delta_L/16}$, $0\le k\le\lceil16T_\ast/\delta_L\rceil$, with every cell value rounded to the nearest multiple of $\delta_L/4$ (an error of at most $\delta_L/8$). For $t\le T_\ast$ the nearest grid time is within $\delta_L/16$, so the corresponding rounded profile is within $\delta_L/4+\delta_L/8$ of $\bar\rho_t$; for $t\ge T_\ast$ the last one is within $\delta_L/8+\delta_L/8+\delta_L/8$. The rounded profiles thus form a $\delta_L/2$-net (in the maximum norm) of $\{\bar\rho_t\}_{t\ge0}$, and by the first claim one of them is within $\frac32\delta_L<2\delta_L$ of $Y(\eta_s)$. Each is computed by a fixed program from $(L,\ell,k)$, and since $\delta_L\ge1/L$ there are $O(L^3\log L)$ of them, so $K\le K(L)+K(\ell)+\log k_{\max}+O(\log\log L)\le5\log L+O(\log\log L)$.
\end{proof}
Thus, once the grain is large enough that $2\delta_L$ is below the grey-level spacing of the smoothing, $\ell\gtrsim G\sqrt{\ln L}$ for $G$ levels, the smoothed state of the interacting automaton is, at all times and with high probability, one of a one-parameter family of profiles fixed by the heat equation, and its complexity is logarithmic. This is the regime of the analytic result of Ref.~\cite{ACO2014} for the non-interacting model; it is asymptotic (for $L=256$ and $G=7$ it requires $\ell\gtrsim100$), whereas Theorem~\ref{S-thm:zero} holds at every grain. The constants are not optimized. For an arbitrary deterministic $\eta_0$ the same proof gives $K_{2\delta_L}(Y(\eta_s))\le K(\eta_0)+O(\log L)$: the automaton cannot raise the complexity of its initial condition by more than a logarithm.

\subsection{Prescribed stirring}
A \emph{stirring protocol} is a sequence of times $t_1<t_2<\dots$ and bijections $\sigma_1,\sigma_2,\dots$ of $\Lambda$, fixed in advance; at time $t_k$ the configuration $\zeta$ is replaced by $\zeta\circ\sigma_k^{-1}$. This models an arbitrary incompressible flow imposed on the lattice gas, however complicated.
\begin{theorem}\label{S-thm:stir}
Under any stirring protocol, and for prescribed time-dependent symmetric bond rates, Theorem~\ref{S-thm:zero} holds with $\rho_t$ the mean field of the stirred process, and so does the concentration statement of Theorem~\ref{S-thm:uniform}; the complexity bound becomes $K_{2\delta_L}(Y)\le K(\text{protocol})+O(\log L)$ up to any polynomial time.
\end{theorem}
\begin{proof}
Permutations of the sites preserve the strong Rayleigh property, and so does the exclusion dynamics with symmetric rates \cite{BBL2009}; by induction over the stirring events the law of $\zeta_t$ is strongly Rayleigh for all $t$, so (i) and (ii) hold. The mean field is obtained by applying the same permutations and the heat semigroup to $\eta_0$, and is computable from the protocol.
\end{proof}
Passive stirring can make the mean field as intricate as the protocol, but it produces no information of its own: the bits of the pattern are the bits of the protocol (Fig.~\ref{S-fig:stir}). Complexity generated by the system itself requires that the flow depend on the configuration.

\subsection{Numerical evidence}\label{S-sm:autnum}
\paragraph*{Simulation.} The lattice is $L\times L$ and periodic; the rows $y<L/2$ are occupied initially, so there are two interfaces. For efficiency we use a parallel update. One sweep consists of four half-sweeps (two lattice directions, two parities); in each, every nearest-neighbour pair of the given direction and parity is exchanged independently with probability $1/2$. Each pair update is the operator $\frac12(I+\tau_{xy})$, a symmetric exclusion step, so the strong Rayleigh property is preserved~\cite{BBL2009} and Theorems~\ref{S-thm:zero} and \ref{S-thm:stir} apply verbatim to the simulated dynamics, with the mean field given by the exact linear recursion $\rho_x,\rho_y\mapsto\frac12(\rho_x+\rho_y)$, which we iterate alongside every run. The surrogate draws independent sites $\eta^{\rm sur}_x\sim{\rm Bernoulli}(\rho_x)$: it has the exact mean field and the thermal variance, and nothing else.

\paragraph*{ACO's measure.} We reimplemented the adjusted coarse-graining of Ref.~\cite{ACO2014}: a centred $g\times g$ moving average with periodic wrap is thresholded into seven equal levels; in each row every cell whose level is within one of the row's majority level is set to the majority level; the array is compressed with gzip (level 9) and the size of a constant array is subtracted. We make no comparison with the absolute byte counts or times of Ref.~\cite{ACO2014}, which depend on implementation details; all comparisons are between models processed by the identical pipeline.

\paragraph*{The hump is reproduced without correlations.} Table~\ref{S-tab:aco} lists peak heights. Relative to the automaton, the surrogate peak differs by at most $13\%$ ($12.8\%$ at $L=128$, $g=8$) and, wherever the excess over the mean-field value exceeds $10$ bytes, its excess differs by at most $17\%$ ($16.2\%$ in the same case: $135.5$ versus $116.6$ bytes). Where the two differ by more than two standard errors ($L=128$, $g=6$ and $8$: $2.6$ and $2.3$ standard errors) the automaton lies \emph{below} the surrogate, as expected from the negative correlations of exclusion. The mean field alone gives at most 35 bytes. The peak falls from $1580$ bytes at $g=4$ to the mean-field value at $g\ge12$ ($L=128$), where block noise is small compared with the level spacing; the trajectory-wise bound of Theorem~\ref{S-thm:uniform} guarantees this asymptotically. For non-interacting walkers the same holds with a Poisson surrogate (Table~\ref{S-tab:walk}): the peaks agree within $6\%$, and the largest difference, $34\pm13$ bytes at $L=128$, $g=8$, is $2.7$ standard errors; at equal grain they look \emph{more} complex than the interacting automaton, because their occupation noise is larger.

\begin{table}[h]
\caption{\label{S-tab:aco}Peak of ACO's adjusted gzip measure (bytes; mean $\pm$ standard error over runs) for the interacting automaton and for the surrogate (exact mean field plus independent Bernoulli noise), and the largest value reached by the mean field alone. Automaton and surrogate are computed in the same runs, and the difference is the mean $\pm$ standard error of the run-by-run differences.}
\begin{ruledtabular}
\begin{tabular}{ccccccc}
$L$ & $g$ & runs & automaton & surrogate & difference & mean field (max)\\ \hline
128 & 4 & 6 & $1580\pm14$ & $1611\pm15$ & $-30\pm24$ & 31\\
128 & 6 & 6 & $484\pm6$ & $526\pm13$ & $-42\pm16$ & 31\\
128 & 8 & 12 & $148\pm4$ & $166\pm6$ & $-19\pm8$ & 31\\
128 & 10 & 6 & $50\pm3$ & $50\pm3$ & $0\pm5$ & 31\\
128 & 12 & 6 & $33\pm2$ & $37\pm2$ & $-3\pm3$ & 31\\
128 & 16 & 6 & $32\pm1$ & $33\pm1$ & $-1\pm2$ & 31\\
192 & 8 & 8 & $274\pm11$ & $284\pm12$ & $-10\pm17$ & 35\\
256 & 8 & 8 & $466\pm17$ & $476\pm19$ & $-10\pm28$ & 34
\end{tabular}
\end{ruledtabular}
\end{table}
\begin{table}[h]
\caption{\label{S-tab:walk}Non-interacting walkers: peak of the same measure (bytes; mean $\pm$ standard error, 6 runs) for the walkers and for the mean field plus independent Poisson noise, their difference (run by run, as in Table~\ref{S-tab:aco}), and the largest value reached by the mean field alone.}
\begin{ruledtabular}
\begin{tabular}{cccccc}
$L$ & $g$ & walkers & Poisson surrogate & difference & mean field (max)\\ \hline
128 & 8 & $627\pm11$ & $593\pm14$ & $34\pm13$ & 31\\
128 & 11 & $209\pm5$ & $206\pm3$ & $4\pm5$ & 30\\
256 & 8 & $2136\pm14$ & $2108\pm14$ & $28\pm19$ & 34\\
256 & 11 & $577\pm23$ & $584\pm22$ & $-7\pm37$ & 34
\end{tabular}
\end{ruledtabular}
\end{table}

\paragraph*{Direct test of Theorem~\ref{S-thm:zero}.} For Fig.~\ref{fig:aut}(b) of the Letter we simulated $256$ replicas at $L=128$ and measured, for each replica $r$, $V_r(t)=N_c^{-1}\sum_i[Y_i-\bar\rho_t(i)]^2/\theta_i(t)$ with the exact mean field and thermal variance, the sum running over the $N_c$ cells of side $8$ with $\ell^2\theta_i>0.02$; the figure shows the replica mean and twice its standard error at 43 logarithmically spaced times up to $4915$ sweeps. After one sweep $V=1.002\pm0.013$, when the few active cells straddle the interfaces; it then drops to $0.651$ at $t=4$, when exclusion correlations across the broadened interface are strongest, and returns to $1.000\pm0.005$ at late times. It never exceeds one by more than $1.2$ standard errors (largest value $1.006\pm0.005$ at $t=1660$). The equilibrium value is $1-\ell^2/L^2$ (fixed particle number). Cell by cell, the largest replica-averaged ratio $\overline{(Y_i-\bar\rho_i)^2}/\theta_i$ over all $7936$ cell-times is $1.38$; replacing the replicas by independent Bernoulli sites with the same mean field gives $1.39$ on average and $1.44$ at the $95\%$ quantile (20 repetitions), so no cell shows excess variance.

\paragraph*{ACO's jump chain.} Theorem~\ref{S-thm:zero} does not cover the jump chain at a fixed number of steps (Sec.~\ref{S-sm:aut}), so we simulated it directly: $256$ replicas at $L=128$, each step exchanging a pair of adjacent unlike particles chosen uniformly among all such pairs (a list of unlike bonds is updated after each exchange), with outputs at $40$ logarithmically spaced step counts from $0.01L^2$ to $2000L^2$. At a fixed step count the mean field is not that of the heat equation, so we measure $V$ against the sample mean: per site, $\hat\rho(x)$ is the replica average; per cell, the variance of the block sum is estimated with the unbiased sample variance and $\theta_i$ with $\frac{S}{S-1}\sum_{x\in B_i}\hat\rho(x)[1-\hat\rho(x)]$, $S=256$, over cells with at least the thermal variance of two free sites. On cells of side $4$, $8$, $16$ and $32$ (1024, 256, 64 and 16 cells) the largest values of $V$ over all times are $1.0018\pm0.0027$, $1.0009\pm0.0058$, $0.991\pm0.011$ and $0.942\pm0.020$, at most $0.7$ standard errors above one; at early times $V$ falls to $0.48$--$0.70$, lower than for the parallel chain, because the steps concentrate on the interface. The largest single-cell ratio, $1.39$ among $21735$ cell-times on side-$4$ cells, is in the range expected from sampling ($\approx1.4$ for independent $\chi^2$ variables with $255$ degrees of freedom). For Fig.~\ref{fig:aut}(b) each output is placed at the sweep count of the parallel chain whose exact mean profile matches its sample-mean row profile best in least squares; the rms mismatch falls from $0.04$ at the first output to the sampling noise ($0.003$) after about $700$ sweeps.

\begin{figure*}[tp]
\centering
\includegraphics[width=\textwidth]{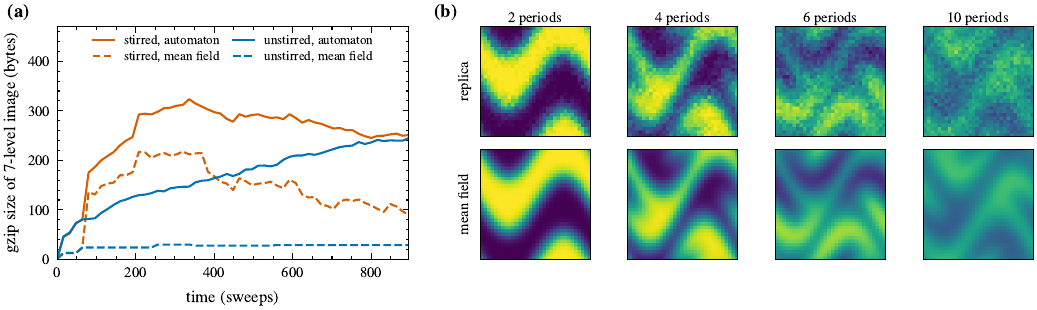}
\caption{\label{S-fig:stir}Prescribed stirring of the interacting automaton ($L=256$, grain $8$; every $64$ sweeps a lattice sine-shear of amplitude $64$, alternately along $x$ and $y$). (a) ACO's gzip measure of the seven-level coarse-grained image for the automaton and for its exact mean field, with and without stirring. Stirring makes the mean field itself intricate, and the automaton adds thermal noise to it. (b) Coarse-grained replica (top) and exact mean field (bottom) after $2$, $4$, $6$ and $10$ stirring periods.}
\end{figure*}

\paragraph*{Prescribed stirring.} After every $\tau=64$ sweeps the lattice, of side $L=256$, is sheared by integer shifts $s(y)={\rm round}[A\sin(2\pi y/L)]$, $A=64$, alternately of the rows along $x$ and of the columns along $y$: a lattice version of the sine flow, and a prescribed permutation of the sites. The mean field obeys the same permutations and the same linear recursion. Figure~\ref{S-fig:stir} shows that stirring raises the gzip measure of the deterministic mean field from about $30$ to a maximum of $218$ bytes after five stirring periods, after which it falls to $89$--$125$ bytes as the pattern homogenizes, so the pattern is far from trivial. Over $56$ times up to $896$ sweeps ($64$ replicas) $V$ stays at or below one, the largest value being $1.004\pm0.006$; the largest per-cell ratio over $51926$ cell-times, $2.15$, lies within the distribution for independent Bernoulli sites with the same mean field (mean $2.01$, $95\%$ quantile $2.28$, 20 repetitions; the spread is larger than for the unstirred chain because there are only $64$ replicas). This agrees with Theorem~\ref{S-thm:stir}: the automaton adds thermal noise to a pattern that is fixed by the protocol.

\section{Weak-noise limit}\label{S-sm:weak}
Consider macroscopic variables $u\in\mathbb{R}^M$ (the fields on a fine grid) obeying
\begin{equation}
du=F(u,t)\,dt+\varepsilon B(t)\,dW_t,\qquad u(0)=u_0+\varepsilon\xi,\quad \xi\sim N(0,\Sigma_0), \label{S-eq:sde}
\end{equation}
with $F$ twice continuously differentiable with bounded derivatives. Let $\bar u(t)$ be the deterministic solution ($\varepsilon=0$), $\Psi(t,s)$ the tangent propagator, $\partial_t\Psi=DF(\bar u(t),t)\Psi$, $\Psi(s,s)=1$, and
\begin{equation}
G_t=\Psi(t,0)\Sigma_0\Psi(t,0)^{\!\top}+\int_0^t\Psi(t,s)B(s)B(s)^{\!\top}\Psi(t,s)^{\!\top}ds \label{S-eq:gram}
\end{equation}
the covariance of the linear response $v(t)=\Psi(t,0)\xi+\int_0^t\Psi(t,s)B\,dW_s$. The coarse variables are $Y=Pu(t)$ with $P$ linear, and the thermal variances are $\theta_i=\varepsilon^2\vartheta_i$, where $\vartheta_i$ is the variance of $(Pv)_i$ in equilibrium. Let $\Gamma_t=\vartheta^{-1/2}PG_tP^{\top}\vartheta^{-1/2}$.

\begin{theorem}\label{S-thm:weak}
For fixed $t$, $\lim_{\varepsilon\to0}\mathcal{C}_\varepsilon(t)$ exists and equals the Gaussian value \eqref{S-eq:wf} for the eigenvalues $\mu_i(t)$ of $\Gamma_t$. In particular the limit is independent of $\varepsilon$, it vanishes if ${\rm tr}\,\Gamma_t\le m$, and it equals $\frac12\log\det\Gamma_t$ if $\Gamma_t\ge1$.
\end{theorem}
\begin{proof}
By the standard small-noise expansion, $\mathbb{E}|u(t)-\bar u(t)-\varepsilon v(t)|^2\le c_t\varepsilon^4$. Let $Z_\varepsilon=\vartheta^{-1/2}P(u(t)-\bar u(t))/\varepsilon$ and $Z=\vartheta^{-1/2}Pv(t)\sim N(0,\Gamma_t)$, defined on the same probability space, so that $\mathbb{E}|Z_\varepsilon-Z|^2=O(\varepsilon^2)$. $\mathcal{C}_\varepsilon(t)$ is the rate--distortion function of $Z_\varepsilon$ for the squared error $m^{-1}|z-\hat z|^2$ at $D=1$. Let $\hat Z$ be produced from $Z$ by a channel at distortion $D'$. Then $I(Z_\varepsilon;\hat Z)\le I(Z;\hat Z)$ by the data-processing inequality, and $\sqrt{\mathbb{E}|Z_\varepsilon-\hat Z|^2/m}\le\sqrt{D'}+\gamma_\varepsilon$ with $\gamma_\varepsilon=O(\varepsilon)$. Hence $R_{Z_\varepsilon}(1)\le R_Z((1-\gamma_\varepsilon)^2)$, and symmetrically $R_Z((1+\gamma_\varepsilon)^2)\le R_{Z_\varepsilon}(1)$. The Gaussian rate--distortion function is continuous in $D$.
\end{proof}

\paragraph*{Hypotheses.} The proof uses only the second-moment estimate $\mathbb{E}|u(t)-\bar u(t)-\varepsilon v(t)|^2\le c_t\varepsilon^4$. It also holds (a) for the discrete-time chains integrated in our simulations, $u_{k+1}=\Phi_k(u_k)+\varepsilon B_k\zeta_k$ with independent Gaussian $\zeta_k$ and maps $\Phi_k$ twice continuously differentiable with bounded derivatives, with $\Psi$ the product of the Jacobians $D\Phi_k$ along $\bar u$ and the integral in Eq.~\eqref{S-eq:gram} replaced by the corresponding sum (Taylor expansion of $\Phi_k$ and induction over $k$); and (b) for drifts whose derivatives grow polynomially, such as the cubic Cahn--Hilliard term, provided the fourth moments of $u$ are bounded on $[0,t]$ uniformly in $\varepsilon$, as they are for the dissipative dynamics studied here. For (b), replace $F$ outside a ball of radius $r$ about the deterministic path by a function with bounded derivatives: the two processes agree up to the exit time from the ball, the exit probability before $t$ is $O(e^{-c\,r^2/\varepsilon^2})$ \cite{FW}, and by the Cauchy--Schwarz inequality the exit event changes the second moment above by $o(\varepsilon^4)$.

\paragraph*{Consequences.}
(1) \emph{No amplification, no complexity.} If the dynamics obey a fluctuation--dissipation relation about a stable state and the initial covariance $\Sigma_0$ is the equilibrium one, $G_t$ is the equilibrium covariance for all $t$; then $\Gamma_t$ has unit diagonal, ${\rm tr}\,\Gamma_t=m$, and $\mathcal{C}=0$. More generally $\mathcal{C}\to0$ whenever the mean variance of the coarse cells does not exceed its thermal value.
(2) \emph{Rise.} A coarse mode amplified by a factor $\mu_i^{1/2}$ above thermal noise contributes $\frac12\log\mu_i$ bits. For exponential amplification at rates $\sigma_i$, and as long as the water level $w$ of Eq.~\eqref{S-eq:wf} does not change, the complexity grows linearly in time, $d\mathcal{C}/dt=\sum_{\mu_i>w}\sigma_i/\ln2$, at a rate that does not depend on the noise strength. Here $\sigma_i$ are the growth rates of the eigenvalues of $\Gamma_t$, i.e.\ of coarse modes, not the eigenvalues of the linearized operator; when the block filter aliases several unstable modes into one coarse mode, its rate lies between theirs (Sec.~\ref{S-sm:more}).
(3) \emph{Saturation.} The linear description fails when the amplified noise becomes of order one, at $t_\varepsilon\simeq\sigma^{-1}\ln(1/\varepsilon)$. If the cell variables are confined to an interval of length $a$, then ${\rm Var}\,Y_i\le a^2/4$ and $V\le a^2/(4\theta)$. If $p$ of the $m$ coordinates fluctuate (one combination being conserved), the Gaussian bound with water level $w=m/p$ and the concavity of the logarithm give $\mathcal{C}\le\frac p2\log^+V$, hence the ceiling
\begin{equation}
\mathcal{C}\le p\,\log^+\frac{a}{2\sqrt\theta}, \label{S-eq:ceil}
\end{equation}
a volume law with a logarithmic dependence on the noise strength. For the Rayleigh--Taylor model $a=1$ up to $1\%$ and $\sqrt\theta=\varepsilon/\ell$, so that each fluctuating coordinate holds at most $\log_2(\ell/2)+\log_2(1/\varepsilon)$ bits; for $2\times2$ cells ($\ell=64$) the constant is $5$ bits.

\section{Scaling form after saturation}\label{S-sm:scal}
Suppose that all cells have the same thermal variance $\theta=\varepsilon^2\vartheta$ (as in the Rayleigh--Taylor model) and that $p$ orthonormal combinations of the cell variables fluctuate, the remaining $m-p$ being conserved and reproduced at no cost. Let $U_\varepsilon\in\mathbb R^p$ be the fluctuating combinations divided by $\sqrt\vartheta$, i.e.\ in units of the thermal standard deviation at unit noise strength. The constraint $\E\,d(Y,\hat Y)\le1$ becomes $\E|U_\varepsilon-\hat U|^2\le m\varepsilon^2$, a mean squared error $D_\varepsilon=m\varepsilon^2/p$ per coordinate, so that $\C_\varepsilon=R_{U_\varepsilon}(D_\varepsilon)$ for the squared-error distortion.

\begin{proposition}\label{S-prop:scal}
Fix $s$ and write $U_\varepsilon$ for the coarse state at time $t_\varepsilon+s$. Suppose that, as $\varepsilon\to0$, $U_\varepsilon$ converges in law to a random vector $U$ with a density, that $\sup_\varepsilon\E|U_\varepsilon|^2<\infty$, and that $h(U_\varepsilon)\to h(U)>-\infty$. Then
\begin{equation}
\C_\varepsilon(t_\varepsilon+s)=p\log_2\frac1\varepsilon+h(U)-\frac p2\log_2\Bigl(2\pi e\,\frac mp\Bigr)+o(1).
\end{equation}
\end{proposition}
\begin{proof}
Lower bound: the Shannon lower bound~\cite{CoverThomas} gives, for every $\varepsilon$, $R_{U_\varepsilon}(D_\varepsilon)\ge h(U_\varepsilon)-\frac p2\log_2(2\pi eD_\varepsilon)=p\log_2(1/\varepsilon)+h(U_\varepsilon)-\frac p2\log_2(2\pi e\,m/p)$. Upper bound: the test channel $\hat U=U_\varepsilon+N_\varepsilon$, with $N_\varepsilon$ independent Gaussian of covariance $D_\varepsilon\mathbb 1$, has distortion exactly $D_\varepsilon$, so $R_{U_\varepsilon}(D_\varepsilon)\le I(U_\varepsilon;U_\varepsilon+N_\varepsilon)=h(U_\varepsilon+N_\varepsilon)-\frac p2\log_2(2\pi eD_\varepsilon)$. Since adding independent noise does not decrease differential entropy, $h(U_\varepsilon+N_\varepsilon)\ge h(U_\varepsilon)\to h(U)$. Conversely $X_\varepsilon=U_\varepsilon+N_\varepsilon\to U$ in law, with $\E|X_\varepsilon|^2\le M$ for all $\varepsilon$. For the centred Gaussian density $\varphi_s$ with covariance $s^2\mathbb 1$, $h(X)=\frac p2\log_2(2\pi s^2)+\E|X|^2/(2s^2\ln2)-D(P_X\|\varphi_s)$ for any $X$ with finite second moment, and relative entropy is lower semicontinuous under convergence in law. Hence $\limsup_{\varepsilon\to0}h(X_\varepsilon)\le\frac p2\log_2(2\pi s^2)+M/(2s^2\ln2)-D(P_U\|\varphi_s)\le h(U)+M/(2s^2\ln2)$ for every $s>0$, and letting $s\to\infty$ gives $\limsup h(X_\varepsilon)\le h(U)$. Uniform integrability of $|X_\varepsilon|^2$ is not needed. The two bounds coincide up to $o(1)$.
\end{proof}

For a fixed law and $D\to0$ this is the asymptotic tightness of the Shannon lower bound~\cite{LinderZamir1994}. The proposition turns a statement about laws, the scaling hypothesis, into the scaling form of the Letter, Eq.~\eqref{eq:scal}, with $c(s)=h(U)-\frac p2\log_2(2\pi e\,m/p)$. Three remarks delimit it.

(1) \emph{The density assumption is essential.} If the law is concentrated near a set of lower dimension, $h(U_\varepsilon)\to-\infty$ and the coefficient of $\log_2(1/\varepsilon)$ is smaller than $p$. For a fixed law and vanishing distortion it is the rate--distortion dimension~\cite{KawabataDembo1994}; here the law itself depends on $\varepsilon$, and what we use is Proposition~\ref{S-prop:dim} below: up to a bounded error, $\C_\varepsilon$ is the entropy of the noise-free part of the state resolved at the thermal scale, which is $d\log_2(1/\varepsilon)$ for a part spread over a $d$-dimensional set. On $2\times2$ cells the nearest-neighbour estimate of $h$ (Sec.~\ref{S-sm:est}) agrees with the Gaussian value at every $\varepsilon$ to within a median of $0.08$--$0.25$ bit, comparable to the bias of the estimator, which is consistent with a density in all three coordinates down to the spacing of the samples, though it cannot exclude structure on finer scales; the conditional ensembles bound $\C$ from below without this assumption, $c_2\ge-7.0$ (Sec.~\ref{S-sm:more}); on finer grids we cannot test this directly, and the Jacobian estimate suggests that from $8\times8$ cells on part of the coordinates are close to functions of the others.

(2) \emph{The scaling hypothesis is pre-asymptotic.} For a single unstable mode it is the scaling theory of the decay of unstable states~\cite{Suzuki1977,Haake1978}: the mode leaves the noise floor as $\varepsilon e^{\sigma t}$, and its amplitude at $t_\varepsilon+s$ is $e^{\sigma s}$ times a Gaussian variable of unit variance, after which the evolution is deterministic. With a band of growth rates, a mode slower than the fastest one by $\Delta\sigma$ is smaller by $\varepsilon^{\Delta\sigma/\sigma}$ at $t_\varepsilon$, so that in the strict limit $\varepsilon\to0$ fewer modes take part. In the Rayleigh--Taylor flow the growth rates of the modes that dominate the coarse coordinates (first branch, $k\le15$) differ by a factor $2.0$--$2.4$ during the linear stage (Fig.~\ref{S-fig:disp}). On $2\times2$ cells the slowest contrast grows at the rate $0.61$--$0.64$, against $\sigma=0.90$ for the fastest, so that at $t_\varepsilon$ it would linearly have reached only $\varepsilon^{1-0.62/0.90}\approx\varepsilon^{0.3}$ of macroscopic size: it is saturated by nonlinear driving from the fast modes, not by its own growth. Over the six decades simulated the histories nevertheless collapse to within $0.3$ bit per coordinate (Sec.~\ref{S-sm:more}). We regard the collapse as an empirical finding over this range and do not claim the strict limit. In spinodal decomposition (Sec.~\ref{S-sm:chc}) the same collapse holds through the whole coarsening stage.

(3) \emph{Thermal noise at the time of observation.} $U_\varepsilon$ includes the instantaneous thermal fluctuation of each cell, whose variance in these units is $\varepsilon^2\to0$; it guarantees a density at every $\varepsilon$ but does not affect the limit.

\subsection{States close to a lower-dimensional family}\label{S-sm:dim}
Write the fluctuating coarse coordinates in thermal units as
\begin{equation}
Y_\varepsilon=\varepsilon^{-1}S_\varepsilon+N_\varepsilon\in\mathbb R^p ,
\end{equation}
where $S_\varepsilon$, the signal, is a function of the microstate, for instance the coarse coordinates of a noise-free stationary state with the collective coordinates (domain positions) of the realization, in units of the thermal standard deviation at $\varepsilon=1$, and $N_\varepsilon=Y_\varepsilon-\varepsilon^{-1}S_\varepsilon$ is the residual. The distortion constraint is $\E|Y_\varepsilon-\hat Y|^2\le pD$. Let $Q_\varepsilon$ be the cube of the lattice $\varepsilon\mathbb Z^p$ that contains $S_\varepsilon$: the signal resolved at the thermal scale.

\begin{proposition}\label{S-prop:dim}
Suppose there are constants $d$, $A$, $\sigma$ and $h_0$ such that for all $\varepsilon\le\varepsilon_0$:
(i) for every ball $B(x,R)$ with $R\ge\varepsilon$, at most $A(R/\varepsilon)^d$ cubes of $\varepsilon\mathbb Z^p$ meet the support of $S_\varepsilon$ inside $B(x,R)$;
(ii) $\E|N_\varepsilon|^2\le p\sigma^2$ and $h(N_\varepsilon\,|\,S_\varepsilon)\ge h_0$.
Then
\begin{equation}
-K_1\le\C_\varepsilon-H(Q_\varepsilon)\le K_2 ,
\end{equation}
with $K_2=\frac p2\log_2[1+p(\frac12+\sigma)^2/D]$ (assumption (ii), second moment, suffices) and $K_1=\frac p2\log_2(2\pi eD)-h_0+\log_2A+d\log_2[(\sigma+1)\sqrt p+1]+\log_2[e(\sigma\sqrt p+2)]$. In particular, if $S_\varepsilon$ has a density on a $d$-dimensional set, bounded above and below uniformly in $\varepsilon$, then $\C_\varepsilon=d\log_2(1/\varepsilon)+O(1)$; if instead $S_\varepsilon$ takes $n$ equally likely values, pairwise further apart than $\sqrt p\,\varepsilon$, then $\C_\varepsilon=\log_2n+O(1)$.
\end{proposition}
\begin{proof}
Let $s_Q$ be the centre of $Q_\varepsilon$ and $V=Y_\varepsilon-\varepsilon^{-1}s_Q=\varepsilon^{-1}(S_\varepsilon-s_Q)+N_\varepsilon$, so that $\E|V|^2\le p(\frac12+\sigma)^2$.
\emph{Upper bound.} A test channel may use any variable jointly distributed with $Y_\varepsilon$, since only the induced conditional law of $\hat Y$ given $Y_\varepsilon$ enters Eq.~\eqref{eq:C} of the Letter. Given $Q_\varepsilon=q$, reconstruct $V$ through the Gaussian test channel of its conditional second moment at distortion $pD$; this costs at most $\frac p2\log_2(1+\E[|V|^2|q]/D)$ bits, because a Gaussian law has the largest rate at given second moment~\cite{CoverThomas}. With $\hat Y=\varepsilon^{-1}s_Q+\hat V$ the distortion constraint holds, and $\C_\varepsilon\le I(Y_\varepsilon;Q_\varepsilon,\hat V)\le H(Q_\varepsilon)+I(V;\hat V|Q_\varepsilon)\le H(Q_\varepsilon)+K_2$, using concavity of the logarithm in the last step.
\emph{Lower bound.} The Shannon lower bound gives $\C_\varepsilon\ge h(Y_\varepsilon)-\frac p2\log_2(2\pi eD)$, and
$h(Y_\varepsilon)=h(N_\varepsilon|S_\varepsilon)+I(Y_\varepsilon;S_\varepsilon)\ge h_0+H(Q_\varepsilon)-H(Q_\varepsilon|Y_\varepsilon)$.
Given $Y_\varepsilon$, the point $\varepsilon Y_\varepsilon$ lies within $\varepsilon|N_\varepsilon|$ of $S_\varepsilon$. With the integer $J=\lceil|N_\varepsilon|\rceil$, $Q_\varepsilon$ is one of the cubes that meet the support inside $B(\varepsilon Y_\varepsilon,\varepsilon(J+\sqrt p))$, at most $A(J+\sqrt p)^d$ of them by (i). Hence $H(Q_\varepsilon|Y_\varepsilon)\le H(J)+\E\log_2[A(J+\sqrt p)^d]$. A non-negative integer of mean $\mu$ has entropy at most $\log_2[e(\mu+1)]$, $\E J\le\sigma\sqrt p+1$, and Jensen's inequality bounds the second term, which gives $\C_\varepsilon\ge H(Q_\varepsilon)-K_1$. The two special cases follow from $H(Q_\varepsilon)=d\log_2(1/\varepsilon)+O(1)$ and $H(Q_\varepsilon)=\log_2n$, respectively.
\end{proof}

The proposition replaces the dimension of a law by a quantity that can be computed for the families that occur: the entropy, at thermal resolution, of the noise-free state selected by the realization. Assumption (i) holds for any smooth $d$-parameter family of states; assumption (ii) asks that, once the collective coordinates are fixed, what remains has thermal size. Both are checked for the final states of spinodal decomposition in Sec.~\ref{S-sm:chc}. The proposition also covers coordinates that relax onto discrete values, which on a lattice is what pinned interfaces do: while their spread around the nearest value exceeds the thermal scale they contribute $\log_2$ of the spread in thermal units, afterwards only $\log_2$ of the number of values.

\section{Fluctuating Rayleigh--Taylor mixing: model and numerical method}\label{S-sm:rt}
\paragraph*{Model.} Equations~(7) of the Letter are the two-dimensional Boussinesq equations in vorticity form, $\bm u=(\partial_y\psi,-\partial_x\psi)$, $\nabla^2\psi=-\omega$, with buoyancy $-g\,c\,\hat{\bm y}$, in a doubly periodic box of side $2\pi$ with $g=1$ and $\nu=\kappa=3\times10^{-3}$. The concentration carries conserved thermal noise of constant strength. On a grid of spacing $h$ its equilibrium law is white, with variance $\varepsilon^2$ on each grid point, so the block average over $\ell\times\ell$ points has the thermal variance $\theta=\varepsilon^2/\ell^2$ used in the Letter. Two simplifications are made. The noise strength is taken independent of $c$ [for an ideal mixture it is proportional to $c(1-c)$], and thermal fluctuations of the velocity are omitted. The latter would add the non-equilibrium (``giant'') concentration fluctuations of a diffusing interface~\cite{VailatiGiglio1997,OrtizSengers}, a second amplification channel; here every bit of complexity comes from the instability. Physically $\varepsilon^2$ is of the order of the inverse number of molecules per grid cell.

\paragraph*{Initial condition.} $\omega=0$ and $c=c_0(y)+\varepsilon z$ with $c_0(y)=\frac12\{\tanh[(y-\pi/2)/w_0]-\tanh[(y-3\pi/2)/w_0]\}$, $w_0=0.05$, and $z$ white with unit variance per grid point and zero mean: a slab of heavy fluid in local equilibrium. Gravity points towards $-y$, so the interface at $y=\pi/2$ is unstable and that at $y=3\pi/2$ is stable. All realizations share $c_0$ and differ only in $z$ and in the noise.

\paragraph*{Integration.} Pseudo-spectral method on $N^2=128^2$ points. Nonlinear terms are evaluated with the $2/3$ rule (wave numbers $|k_x|,|k_y|<N/3$); modes beyond the cut-off carry equilibrium noise only and do not enter the nonlinear terms. Time stepping is fourth-order Runge--Kutta with integrating factors for viscosity and diffusion, with $\Delta t=\min\{0.05,\,2/[(N/3)\max(|u_x|+|u_y|)]\}$. After each step the scalar receives the kick $\hat c_{\bm k}\to\hat c_{\bm k}+\varepsilon(1-e^{-2\kappa k^2\Delta t})^{1/2}\hat\xi_{\bm k}$ with $\xi$ white. Together with the integrating factor $e^{-\kappa k^2\Delta t}$ this is the exact update of an Ornstein--Uhlenbeck process whose stationary law is white noise of variance $\varepsilon^2$ per point; the mean ($\bm k=0$) is not forced. In the absence of flow the scalar therefore has exactly its equilibrium statistics for any $\Delta t$ (discrete fluctuation--dissipation), which we verified: with the buoyancy switched off, $V=1$ within sampling error at all grains and times. Coarse fields are stored in double precision every $0.25$ time units.

\begin{figure*}[tp]
\centering
\includegraphics[width=\textwidth]{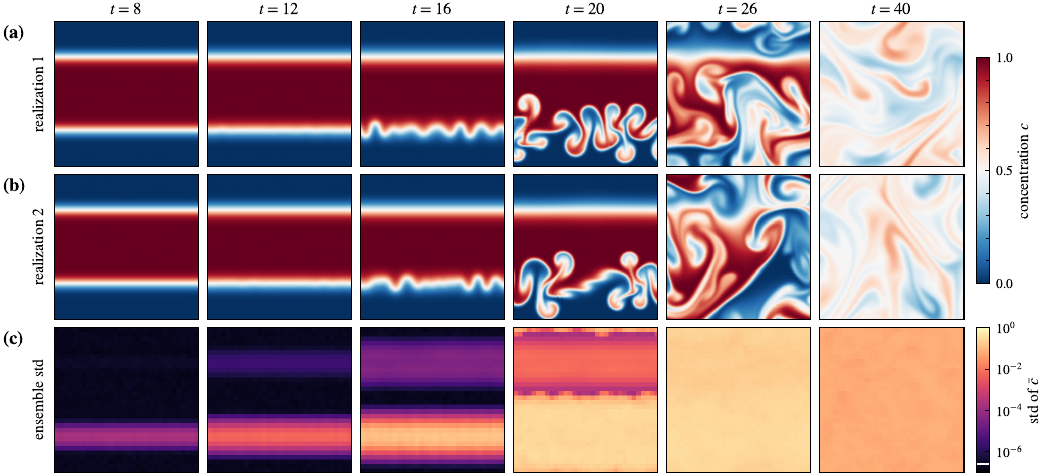}
\caption{\label{S-fig:fields3}As Fig.~\ref{fig:fields} of the Letter ($\varepsilon=10^{-6}$), with (c) the standard deviation over 64 realizations of the concentration averaged over $4\times4$ grid points; the white mark on the color bar is the thermal value. At the unstable interface the noise is amplified by almost six orders of magnitude before the plumes become visible ($t\approx16$).}
\end{figure*}

\paragraph*{Ensembles.} For each $\varepsilon\in\{10^{-2},10^{-4},10^{-6},10^{-8}\}$: 64 realizations up to $t=50$; Fig.~\ref{S-fig:fields3} shows two of them at $\varepsilon=10^{-6}$ and the spread of the coarse field over the ensemble. Further ensembles of 32 realizations run to $t=1600$ at $\varepsilon=10^{-2}$ (with $\Delta t\le0.2$ and a Courant number of $2.5$), and to $t=3000$ and $4500$ at $\varepsilon=10^{-4}$ and $10^{-6}$ (Courant number $2$), for the decay. Conditional ensembles are described in Sec.~\ref{S-sm:est}. The scalar stays within $1.1\%$ of $[0,1]$ (noise included). Resolution and sensitivity checks are in Sec.~\ref{S-sm:more}.

\section{Linear-response calculation}\label{S-sm:lin}
The exact solution of Eq.~\eqref{eq:rt} of the Letter without noise is $\bm u=0$, $\bar c(y,t)=e^{t\kappa\partial_y^2}c_0$. Linearizing about it, the Fourier components of $(\omega,c)$ with $x$-wave number $k$ decouple from the others and obey
\begin{equation}
\partial_t\hat\omega=-\nu(k^2-\partial_y^2)\hat\omega-igk\,\hat c,\qquad
\partial_t\hat c=-\hat v\,\partial_y\bar c(y,t)-\kappa(k^2-\partial_y^2)\hat c+\text{noise},
\end{equation}
with $\hat v=-ik\hat\psi$ and $(k^2-\partial_y^2)\hat\psi=\hat\omega$; we write this as $\partial_t(\hat\omega,\hat c)=\mathsf L_k(t)(\hat\omega,\hat c)+\text{noise}$. In thermal units ($\varepsilon=1$) the covariance $\mathsf C_k(t)$ of $(\hat\omega,\hat c)$, a $2N\times2N$ matrix in the $k_y$ representation, obeys the Lyapunov equation
\begin{equation}
\dot{\mathsf C}_k=\mathsf L_k\mathsf C_k+\mathsf C_k\mathsf L_k^{\dagger}+\mathsf S_k,\qquad \mathsf C_k(0)={\rm diag}(0,1),\qquad \mathsf S_k={\rm diag}\bigl(0,\,2\kappa(k^2+k_y^2)\bigr),
\end{equation}
which is Eq.~\eqref{eq:gram} of the Letter in differential form. We integrate it with fourth-order Runge--Kutta ($\Delta t=0.025$) for all $|k|<N/3$, with the same truncation as the simulation. The covariance of the block averages follows by applying the block-average transfer function, $|W_\ell(k)|^2=[\sin(\pi k\ell/N)/(\ell\sin(\pi k/N))]^2$, summing over the aliases $k\equiv q\ ({\rm mod}\ n)$ of each coarse wave number $q$, and projecting in $y$; the $k=0$ sector is thermal with the conserved total removed. Equation~(2) then gives $\C(t)$ with no adjustable parameter. In double precision the calculation is reliable while the largest eigenvalue is below about $10^{15}$, i.e.\ for $t\le19$; this covers the linear stage of all ensembles except the last two time units of $\varepsilon=10^{-8}$.

\begin{figure*}[tp]
\centering
\includegraphics[width=\textwidth]{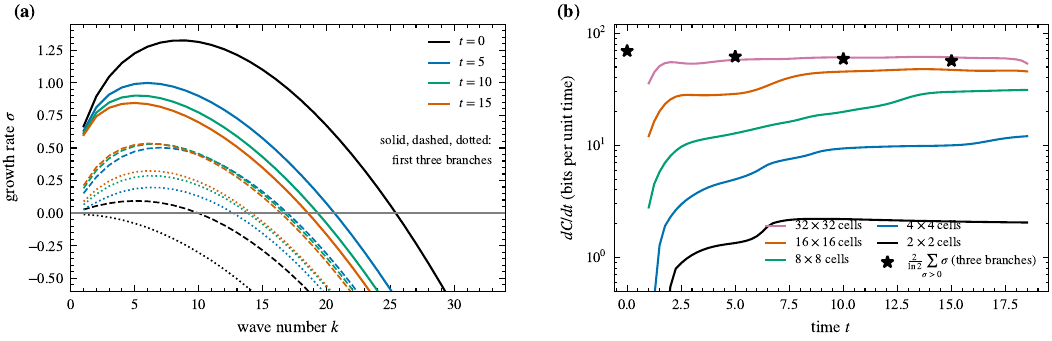}
\caption{\label{S-fig:disp}Linear stability of the diffusing interface. (a) Growth rates of the first three branches (solid, dashed, dotted) at $t=0$, $5$, $10$ and $15$. (b) Rate of growth of the weak-noise limit of $\C$ on five grids; stars mark $(2/\ln2)\sum_{\sigma>0}\sigma$ over all unstable modes. On $32\times32$ cells the coarse modes resolve the unstable modes and the two agree.}
\end{figure*}

The instantaneous growth rates (eigenvalues of $\mathsf L_k$) are shown in Fig.~\ref{S-fig:disp}. At $t=0$ the fastest mode is $k=9$ with $\sigma=1.33$, the first branch is unstable for $k\le25$ (a second one, weakly, for $k\le9$), and $\sigma(k=1)=0.67$. As the interface diffuses the rates of the first branch decrease ($\sigma_{\max}=1.00$, $0.90$, $0.85$ at $t=5$, $10$, $15$), while a second and a third branch, with nodes across the diffuse layer, become unstable. For $5\le t\le15$ there are $48$ unstable pairs $(k,\text{branch})$, i.e.\ $96$ real amplified directions, and the total production rate $(2/\ln2)\sum_{\sigma>0}\sigma$ is $62$, $59$ and $57$ bits per unit time at $t=5$, $10$ and $15$ [Fig.~\ref{S-fig:disp}(b)].

\section{Estimators}\label{S-sm:est}
Throughout, an $n\times n$ grain means $m=n^2$ cells of $\ell=N/n$ points. The total $\sum_iY_i$ is conserved exactly and carries no noise; the remaining $p=m-1$ coordinates share the distortion budget, so that the water level in Eq.~\eqref{eq:wf} of the Letter is $w=m/p$ when all of them are super-thermal.

\paragraph*{Upper bound (all grains).} For any law of $Y$, $\C$ is at most the Gaussian value, Eq.~\eqref{eq:wf}, of its covariance~\cite{CoverThomas}. The ensemble is statistically homogeneous in $x$, so the covariance is block diagonal in the $x$-Fourier index $q$. For each $q$ we diagonalize the $n\times n$ covariance of the Fourier coefficients over the 64 realizations (a Karhunen--Lo\`eve basis in $y$) and insert all eigenvalues, in thermal units, in Eq.~\eqref{eq:wf}. We compute them as squared singular values of the centred data rather than by diagonalizing the sample covariance: at $\varepsilon=10^{-8}$ the eigenvalues span about $18$ decades in thermal units, and forming the covariance would turn the exact zero of the conserved total into round-off of up to $10^2$ thermal units. For a Gaussian sample the expectation of $\frac12\log_2\det$ of a sample covariance with $R-1$ degrees of freedom is below the true value by a known amount (Wishart); the resulting bias of the upper bound is $-0.17\%$ to $-0.65\%$ at $n=8$ and $-0.38\%$ to $-1.49\%$ at $n=16$ (largest at $\varepsilon=10^{-2}$), and is not corrected. As a control we switched the buoyancy off ($g=0$; 64 realizations, $\varepsilon=10^{-6}$, $t\le20$): the mean cell variance is $V=0.96$, $0.975$, $0.99$ at $n=4$, $8$, $16$ (below one because the conserved total carries no noise), and the estimate of $\C$ is zero at $n=2$ and, at all times, below $0.12$ bit at $n=4$ and below $1$ bit at $n=8$ and $16$ (time averages $0.01$--$0.04$ bit), the positive fluctuations of a sample covariance.

\paragraph*{Coarsest grain, $n=2$.} Three coordinates remain: the top--bottom contrast and the left--right contrasts of the two rows. Here the law of $Y$ can be estimated directly. The Shannon lower bound~\cite{CoverThomas} for the squared-error distortion reads $\C\ge h(Z)-\frac p2\log_2(2\pi e\,m/p)$, with $h$ the differential entropy of the coordinates $Z$ in thermal units. We estimate $h$ with the Kozachenko--Leonenko nearest-neighbour estimator ($k=3$) after whitening, for 8 translations of the block grid along $x$, and average. For Gaussian samples of the same size the estimator is biased by $0.12$ bit, which we do not correct. The Gaussian upper bound and this lower estimate differ by a median of $0.08$--$0.25$ bit over the whole history, and by at most $2.6$ bits, during the fast rise when the law is strongly non-Gaussian. The lower estimate assumes that the density is smooth on the scale of the nearest-neighbour distance: it cannot resolve structure finer than the spacing of the samples, and for a law concentrated near a manifold thinner than this spacing it would stay close to the Gaussian value while the true entropy is far lower. The conditional ensembles below give bounds that do not rely on it ($c_2\ge-7.0$, Sec.~\ref{S-sm:more}).

\paragraph*{Jacobian estimate (all grains with $p\le120$).} Fix a parent realization and let $\tilde J(t)$ be the $p\times d$ matrix of derivatives of the coarse coordinates at time $t$, in thermal units, with respect to $d$ coordinates of the initial noise at thermal amplitude. We use a $d=120$ dimensional subspace $S$ concentrated on the unstable interface: $\cos kx$ and $\sin kx$ for $k=1,\dots,20$, each multiplied by three vertical profiles centred on $y=\pi/2$ [$e^{-k|y-\pi/2|}$, ${\rm sgn}(y-\pi/2)e^{-k|y-\pi/2|}$ and a narrow Gaussian], orthonormalized on the grid. $\tilde J$ is obtained by finite differences from $121$ runs that share all the noise of the parent, run $r$ having its initial noise displaced by $h$ along the $r$-th basis vector ($h=10^{-5}$, and $10^{-4}$ at $\varepsilon=10^{-8}$). The estimate $T(t)$ is the Gaussian value, Eq.~\eqref{eq:wf} of the Letter, of the squared singular values of $\tilde J$.

Its meaning is the following. Let $E$ be a fixed $p$-dimensional subspace of noise space, $a\in\mathbb R^p$ the standard normal coordinates in $E$ and $H$ all other noise. Given $H$, $Y=\Phi_H(a)$ with $\Phi_H$ smooth, and the change-of-variables formula gives
\begin{equation}
h(Y|H)=\E\log\bigl|\det D\Phi_H(a)\bigr|+h(a)-F,\qquad F=H(\iota\,|\,Y,H)\ge0, \label{S-eq:area}
\end{equation}
where $\iota$ labels the preimage of $Y$ to which $a$ belongs; $F$ is at most $\log_2$ of the number of preimages, $p$ bits for a map whose components are quadratic (B\'ezout). With the Shannon lower bound of the conditional law, $\C\ge R_{Y|H}(1)\ge h(Y|H)-\frac p2\log_2(2\pi e\,m/p)$, i.e.
\begin{equation}
\C\ \ge\ \E\,\tfrac12\log_2\det\bigl(\tilde J_E\tilde J_E^{\top}\bigr)-\tfrac p2\log_2\frac mp-F, \label{S-eq:tanglb}
\end{equation}
where $\tilde J_E$ is the restriction of the Jacobian to $E$. $T$ evaluates the first two terms along one realization, with $E$ spanned by the leading right singular vectors of $\tilde J$. It is therefore an estimate, not a bound: besides $F$, it neglects the fluctuations of $\log\det$ between realizations and the dependence of $E$ on the realization. A second parent realization would test the former. We use $T$ during the rise, where the map is weakly nonlinear; after saturation the derivatives keep growing while the spread does not, and we cap each singular value at the largest principal standard deviation of the full ensemble ($T_{\rm sat}$). The same estimate with respect to all noise coordinates, initial and later, follows from the $\delta$-ensembles below as the Gaussian value of their covariance divided by $\delta^2$; on $4\times4$ cells it agrees with $T$ to within $1$--$5\%$.

\paragraph*{Conditional ensembles (lower bound).} By Eq.~\eqref{S-eq:cond}, $\C\ge R_{Y|H}(1)$ for any side information $H$, and $H$ may be any random variable defined jointly with the noise. We use two constructions in which all members share the noise of a parent realization except in a subspace, so that given $H$ they form a cloud around the parent. If the cloud evolves linearly, the conditional law of $Y$ is Gaussian and $R_{Y|H}(1)$ is given exactly by Eq.~\eqref{eq:wf} of the Letter applied to the conditional covariance, with no assumption on the law of $Y$. Two approximations remain in both constructions: we evaluate one parent and rely on self-averaging [$R_{Y|H}(1)$ is an average over $H$ with a common water level; a second parent at $\varepsilon=10^{-6}$ changes the Jacobian estimate on $4\times4$ cells by $3$--$5\%$, Sec.~\ref{S-sm:more}], and linearity is verified numerically, to the tolerance stated.

(i) \emph{$\delta$-ensembles.} The unit white noise entering a member (initial condition and every later kick) is $\xi=\sqrt{1-\delta^2}\,\xi_0+\delta\,\xi_1$, with $\xi_0$ the parent noise and $\xi_1$ independent; $H=\xi_0$, and the construction is an exact decomposition of the noise law. We ran $\delta=10^{-2},10^{-3},10^{-4}$, $128$ members each, at $\varepsilon=10^{-6}$, sharing $\xi_0$ and the sequence of time steps. Linearity is tested by the scaling of the conditional covariance with $\delta^2$: in the leading $m'$ principal directions of the cloud the log-determinant must change between consecutive $\delta$ by $m'\log_2(\delta_a/\delta_b)$ to within $3\%$, and the bound is the Gaussian value of those $m'$ eigenvalues with the full distortion budget $m$ (discarding coordinates can only lower the rate). The sample covariance has $127$ degrees of freedom, which limits the method to $n\le8$.

(ii) \emph{Capped ensembles.} In the subspace $S$ the parent coefficients $\alpha_0$ are replaced by $\alpha=A\alpha_0+B\eta$, with $\eta$ standard normal, $B$ symmetric and $A=(1-B^2)^{1/2}$, so that every member's noise is still white noise of thermal strength. In the linear regime the conditional covariance at time $t$ is $\tilde J B^2\tilde J^{\top}$. The linear range is set pointwise at the fine scale: a cloud capped only in the coarse coordinates is grossly nonlinear in the fine cells, because weakly amplified coarse directions carry large fine-scale responses (a pilot run gave $\rho\sim1$--$30$, see below). We therefore choose $B^2=W{\rm diag}(b)W^{\top}$, with $W$ the right singular vectors of $\tilde J$ at a target time $t^*$, and amplitudes $b\ge0$ that maximize the predicted bound $\frac12\sum_j\log_2(1+g_jb_j)$ subject to a cap $c$ on the standard deviation of the cloud in every cell of $4\times4$ grid points at $t^*$ (a concave program, solved by sequential quadratic programming). For each $\varepsilon\in\{10^{-4},10^{-6},10^{-8}\}$ a design ensemble of $121$ members (the parent and $30$ groups of $4$; parent noise seed $777$, member seed $7$) contains groups for five target times $t^*$ from $t_{\max}-6$ to $t_{\max}+2$, caps $c=0.01$, $0.02$, $0.04$ (the macroscopic range is $1$), and designs that maximize the predicted bound on $4\times4$ or on $8\times8$ cells; the time step is limited to $0.01$ and the sequence of time steps is shared. Selecting the best of $30$ designs on four members each biases the bound upward. We therefore re-ran the selected design with $40$ new members (seed $11$) and evaluate the bound only on them, at the output times $t^*-6\le t\le t^*+3$. A second parent (seed $778$) at $\varepsilon=10^{-6}$ was treated in the same way. The conditional covariance is the linear prediction; the members serve only to verify linearity. Linearity is verified member by member: for each principal direction $j$ of the predicted conditional covariance, $\rho_j$ is the rms over members of the difference between the actual and the linearly predicted projection, in units of the predicted standard deviation. Only directions with $\rho_j\le0.1$ on the $40$ verification members and predicted variance above thermal are retained, and the bound is the Gaussian value of their eigenvalues with the full budget $m$; by a second-order expansion the residual non-Gaussianity changes the conditional entropy by at most about $1.44\,p\rho^2$ bits. Because the design uses the Jacobian of the parent, it is not an exact decomposition of the noise law, as (i) is; the construction is exact for any design fixed in advance, and the parent enters only through a tangent map that is constant across the cloud to the verified accuracy. We therefore report (ii) as a numerically verified lower bound and (i) as the more conservative one.

\emph{Why the lower bounds are loose.} Any bound obtained from a linearly responding cloud is limited by the pointwise linear range. On $4\times4$ cells the cloud must stay below a few percent of the macroscopic range in every fine cell, while the full ensemble fills the range; the bound therefore lies below $\C$ by roughly $\log_2$ of the ratio of the two spreads, $6$--$8$ bits per coordinate, even where the Gaussian upper bound is tight. What the lower bounds establish is that $\C_{\max}/p-\log_2(1/\varepsilon)$ stays within a bracket of fixed width, $[-8.0,1.93]$ on $4\times4$ cells, while $\log_2(1/\varepsilon)$ doubles (Sec.~\ref{S-sm:more}).

\section{Additional results}\label{S-sm:more}
\begin{figure*}[tp]
\centering
\includegraphics[width=\textwidth]{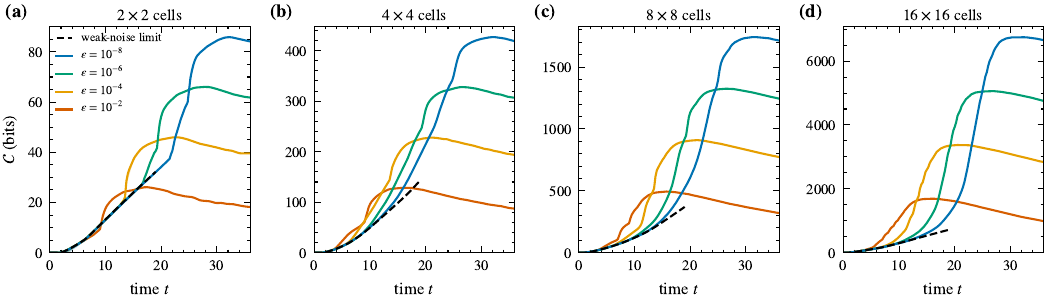}
\caption{\label{S-fig:linall}Weak-noise limit (dashed, reliable for $t\le19$) and Gaussian values of the four ensembles on (a) $2\times2$, (b) $4\times4$, (c) $8\times8$ and (d) $16\times16$ cells. In (a) the bands extend down to the nearest-neighbour estimate of the Shannon bound.}
\end{figure*}

\begin{figure*}[tp]
\centering
\includegraphics[width=\textwidth]{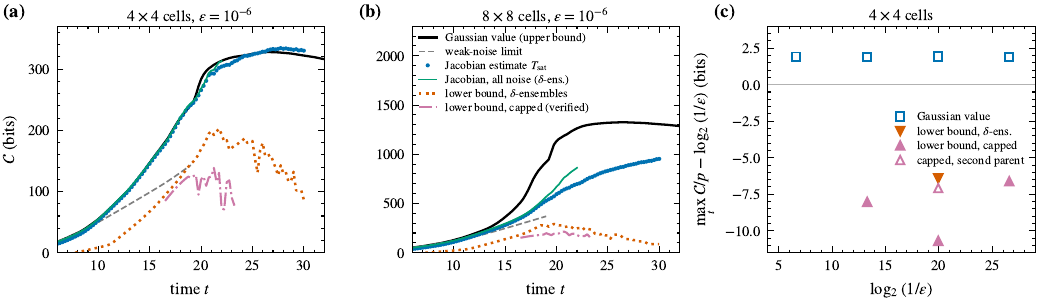}
\caption{\label{S-fig:brackets}Estimates and bounds on (a) $4\times4$ and (b) $8\times8$ cells at $\varepsilon=10^{-6}$: Gaussian value of the ensemble covariance (upper bound), weak-noise limit, Jacobian estimate along one realization, $T_{\rm sat}$, in which the singular values are capped (saturated) at the largest ensemble standard deviation, the same estimate with respect to all noise coordinates from the $\delta$-ensembles (shown while the cloud is linear), and lower bounds from conditional ensembles ($\delta$-ensembles, dotted; capped ensembles evaluated on $40$ members not used in their design, dash-dotted, shown in the evaluation window). (c) Maxima over time per coordinate relative to $\log_2(1/\varepsilon)$ on $4\times4$ cells: Gaussian values (upper bounds) and the lower bounds from both kinds of conditional ensembles; open triangle: verified capped ensemble of a second parent realization.}
\end{figure*}

\paragraph*{Linear response and ensembles on all grains.} Table~\ref{S-tab:lin} and Fig.~\ref{S-fig:linall} compare the weak-noise limit (Sec.~\ref{S-sm:lin}) with the Gaussian values of the four ensembles. On $2\times2$ cells the ensemble at $\varepsilon=10^{-8}$ follows the linear response to within $0.15$ bit up to $32$ bits ($t=19$, beyond which the linear calculation loses precision), while those at $\varepsilon=10^{-2}$, $10^{-4}$ and $10^{-6}$ leave it at $5$, $20$ and $28$ bits, $20$--$45\%$ of their peak values; a nonlinear burst then carries $\C$ to saturation. The slope of the common curve, $2.1$ bits per time unit, is Eq.~\eqref{eq:rate} of the Letter for the two left--right contrasts, whose amplitudes grow at the rates $0.82$--$0.90$ and $0.61$--$0.64$: the first is fed by fast modes aliased into the cell averages, the second follows the slowest unstable mode. On finer grids the ensembles leave the linear-response curve earlier, at roughly half the time of saturation: coarse coordinates that are not excited linearly are driven at second order by products of independent amplified modes, whose variance grows at twice the rate. This is genuine information, not an artifact of the Gaussian estimate: for $Y_2=q\,z_1z_2$ with $z_{1,2}$ independent amplified modes, $Y_2$ is a new random coordinate whose entropy grows as $\log_2$ of its spread. The Jacobian estimate, which contains these terms because it is measured along the actual nonlinear trajectory, reproduces the ensembles on $4\times4$ cells (Fig.~\ref{S-fig:brackets}).

\begin{table}[h]
\caption{\label{S-tab:lin}Weak-noise limit (``lin'') and Gaussian values of the ensembles, in bits, on $n\times n$ cells. The weak-noise calculation is reliable up to $t=19$.}
\begin{ruledtabular}
\begin{tabular}{rrrrrrr}
$n$ & $t$ & lin & $\varepsilon=10^{-2}$ & $10^{-4}$ & $10^{-6}$ & $10^{-8}$\\ \hline
2 & 4 & 2.1 & 2.1 & 2.1 & 2.1 & 2.0 \\
2 & 8 & 8.9 & 7.4 & 8.8 & 8.9 & 8.7 \\
2 & 12 & 17.6 & 22.6 & 17.4 & 17.6 & 17.5 \\
2 & 16 & 26.0 & 25.6 & 40.4 & 26.0 & 25.9 \\
2 & 19 & 32.2 & 25.5 & 44.4 & 40.5 & 32.1 \\
4 & 4 & 8.1 & 11.0 & 8.4 & 7.7 & 8.1 \\
4 & 8 & 32.3 & 50.9 & 46.3 & 32.5 & 32.8 \\
4 & 12 & 69.0 & 117.9 & 116.6 & 86.6 & 71.2 \\
4 & 16 & 108.7 & 128.4 & 208.7 & 169.5 & 128.7 \\
4 & 19 & 143.1 & 125.1 & 224.8 & 241.1 & 192.7 \\
8 & 4 & 27.1 & 33.5 & 26.8 & 26.0 & 27.1 \\
8 & 8 & 83.9 & 204.9 & 107.0 & 83.3 & 83.6 \\
8 & 12 & 164.2 & 448.4 & 368.7 & 193.3 & 165.6 \\
8 & 16 & 277.1 & 493.8 & 814.8 & 453.9 & 316.4 \\
8 & 19 & 369.9 & 477.8 & 899.5 & 919.7 & 522.1 \\
16 & 4 & 79.3 & 90.7 & 74.8 & 76.6 & 77.2 \\
16 & 8 & 211.6 & 624.2 & 251.5 & 206.8 & 206.4 \\
16 & 12 & 392.5 & 1514.8 & 1076.6 & 481.4 & 394.8 \\
16 & 16 & 581.8 & 1691.1 & 2945.0 & 1216.6 & 709.4 \\
16 & 19 & 719.7 & 1638.5 & 3352.2 & 3236.6 & 1222.3 \\
\end{tabular}
\end{ruledtabular}
\end{table}

\paragraph*{Peaks.} Table~\ref{S-tab:peaks} lists the maxima of the Gaussian values and their times. The peak values grow as $p\log_2(1/\varepsilon)$: linear fits give slopes $3.00$, $15.0$, $62.6$ and $254$ for $p=3$, $15$, $63$ and $255$. The constant $c_n$ of the peak values, $\C_{\max}=p\,[\log_2(1/\varepsilon)+c_n]$ in the Letter, decreases on finer grids, from $2.06$ ($2\times2$) to $-0.06$ ($16\times16$), and varies by at most $0.12$ over the six decades. \emph{Sampling bias.} A parametric bootstrap that regenerates Gaussian ensembles of the same size from the estimated covariance ($100$ replicates, blockwise in the $x$-Fourier basis) shows that the finite ensemble lowers the Gaussian values at the peaks by $0.022$--$0.025$ bit per coordinate on $2\times2$ cells, $0.023$--$0.029$ on $4\times4$ cells, $0.05$ on $8\times8$ and $0.10$ on $16\times16$ cells. Corrected, $c_2=2.08\pm0.02$ and $c_{16}$ rises from $-0.06$ to $0.04$; the slopes of the peak values change by less than $0.01$ per coordinate. The peak time moves by $\ln(100)/\sigma_{\rm eff}$ per factor $100$ in noise, with $\sigma_{\rm eff}=0.92$, $0.93$ and $0.85$ on $2\times2$, $4\times4$ and $8\times8$ cells.

\begin{table}[h]
\caption{\label{S-tab:peaks}Peak of the Gaussian value of $\C$ (bits) and its time (in parentheses), and $c_n=\C_{\max}/p-\log_2(1/\varepsilon)$ averaged over the four noise strengths. On $2\times2$ cells the Gaussian value coincides with the nearest-neighbour estimate to within $0.2$ bit at the peak.}
\begin{ruledtabular}
\begin{tabular}{rrrrrr}
$n$ & $\varepsilon=10^{-2}$ & $10^{-4}$ & $10^{-6}$ & $10^{-8}$ & $c_n$\\ \hline
2 & 26.1 (17.25) & 46.0 (22.75) & 66.1 (28.00) & 85.9 (32.25) & $2.06$\\
4 & 128.4 (17.25) & 227.9 (21.00) & 328.0 (26.50) & 426.9 (32.00) & $1.91$\\
8 & 494.5 (15.50) & 910.3 (21.00) & 1325.6 (26.50) & 1742.7 (31.75) & $1.14$\\
16 & 1691.1 (16.00) & 3377.4 (21.25) & 5060.0 (27.00) & 6753.1 (31.25) & $-0.06$\\
\end{tabular}
\end{ruledtabular}
\end{table}

\begin{figure*}[tp]
\centering
\includegraphics[width=\textwidth]{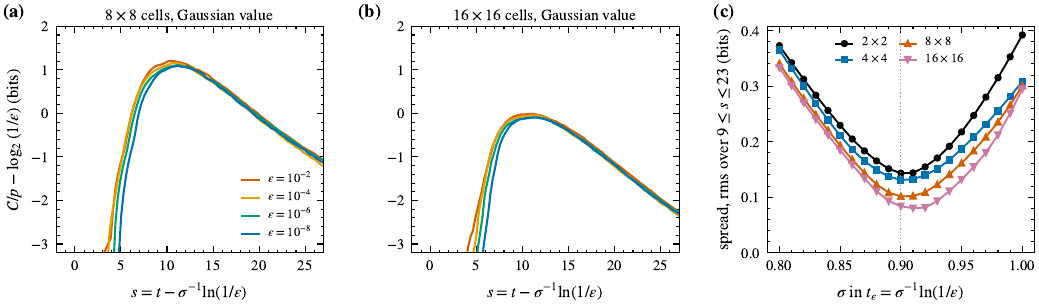}
\caption{\label{S-fig:collapse}Scaling collapse of the Gaussian values on (a) $8\times8$ and (b) $16\times16$ cells, as in Fig.~\ref{fig:laws}(b) of the Letter. (c) Rms spread of the four collapsed histories per coordinate for $9\le s\le23$, as a function of the rate $\sigma$ used for the time shift; dotted line: $\sigma=0.90$.}
\end{figure*}

\paragraph*{Scaling collapse.} For each grain and trial rate $\sigma$ we shift the four histories by $t_\varepsilon=\sigma^{-1}\ln(1/\varepsilon)$ and $p\log_2(1/\varepsilon)$ and measure, for $9\le s\le23$, the spread (largest minus smallest of the four curves) per coordinate. The rms spread is smallest at $\sigma=0.90$, $0.90$, $0.90$ and $0.91$ on $2\times2$, $4\times4$, $8\times8$ and $16\times16$ cells, with rms values $0.14$, $0.13$, $0.10$ and $0.08$ bit and maxima $0.22$, $0.26$, $0.21$ and $0.18$ bit per coordinate (Fig.~\ref{S-fig:collapse}). The common value $\sigma=0.90$ is the maximal growth rate of the diffusing interface at $t=10$. On $2\times2$ cells the collapse holds for the nearest-neighbour estimate as well, i.e.\ for the law and not only for its covariance.

\paragraph*{Brackets on $4\times4$, $8\times8$ and $2\times2$ cells.} Figure~\ref{S-fig:brackets} collects, at $\varepsilon=10^{-6}$, the Gaussian value, the Jacobian estimate, and the lower bounds. On $4\times4$ cells the ratio of the Jacobian estimate to the Gaussian value, averaged over $8\le t\le t_{\max}-2$, is $1.00$, $0.98$ and $0.96$ at $\varepsilon=10^{-4}$, $10^{-6}$ and $10^{-8}$ (extremes $0.86$ and $1.03$), and within one time unit of the peak it is $1.04$, $1.01$ and $0.99$. On $8\times8$ cells the ratio is $0.80$--$0.90$ early in the rise, falls to $0.52$--$0.56$ and recovers to $0.61$--$0.67$ at $t_{\max}-2$ (averages $0.68$--$0.74$); the estimate with respect to all noise coordinates from the $\delta$-ensembles is higher ($0.60$--$0.95$ of the Gaussian value between $t=18$ and $28$) but also below it. The $\delta$-ensembles give the lower bounds $202.8$ bits on $4\times4$ cells (at $t=21.75$, where the Gaussian value is $311.6$) and $292.0$ bits on $8\times8$ cells (at $t=19.75$; Gaussian value $1096$). The capped ensembles, designed on groups of four members and evaluated on $40$ members not used in the design (Sec.~\ref{S-sm:est}), give on $4\times4$ cells the bounds $78.9$, $138.6$ and $299.5$ bits at $\varepsilon=10^{-4}$, $10^{-6}$ and $10^{-8}$ (at $t=17.25$, $21.25$ and $28.5$; $13$, $10$ and $14$ of the $15$ directions retained). With the looser retention tolerance $0.2$ they would be $92.1$, $151.6$ and $318.3$ bits; we quote the stricter values. With the best bound at each noise strength (at $10^{-6}$ the $\delta$-ensemble) the lower bounds lie $8.0$, $6.4$ and $6.6$ bits per coordinate below $\log_2(1/\varepsilon)$ [Fig.~\ref{S-fig:brackets}(c) and Fig.~\ref{fig:laws}(c) of the Letter]. With the Gaussian values of Table~\ref{S-tab:peaks}, the constant $c_4$ of the peak values is thus bracketed at every noise strength, $-8.0\le c_4\le1.93$ ($1.96$ with the bias correction above; averages over the noise strengths $1.91$ and $1.94$), and the bracket keeps a width of $8$--$10$ bits while $\log_2(1/\varepsilon)$ doubles. The same ensembles bound $\C$ on $2\times2$ cells (\texttt{prl/cap\_n2.py}): $18.8$, $54.9$ and $63.6$ bits at $\varepsilon=10^{-4}$, $10^{-6}$ and $10^{-8}$ (at $10^{-6}$ the $\delta$-ensemble, at $t=25.25$; capped ensembles of the first and second parent $41.4$ and $46.4$ bits), i.e.\ $7.0$, $1.6$ and $5.4$ bits per coordinate below $\log_2(1/\varepsilon)$, so that $-7.0\le c_2\le2.11$ with the bias-corrected Gaussian values. These bounds use neither the nearest-neighbour estimator nor any assumption on the law of $Y$, only the verified linear evolution of each cloud and the self-averaging of single-parent evaluations (below). That the brackets on both grids do not widen while $\log_2(1/\varepsilon)$ doubles establishes the leading term $p\log_2(1/\varepsilon)$ for $\C$ itself, but not $c_n$. On $8\times8$ cells the designed clouds leave the linear range in many directions near the peak, and we do not use them for the scaling. A second parent realization at $\varepsilon=10^{-6}$, with its own Jacobian run and its own verified capped ensemble, gives the bound $192.8$ bits on $4\times4$ cells (at $t=26.5$, $14$ of $15$ directions retained), between the capped and the $\delta$-ensemble bounds of the first parent, and a Jacobian estimate $3$--$5\%$ lower during the rise ($0.91$--$0.95$ of the Gaussian value for $8\le t<20$, against $0.96$--$0.99$); on $8\times8$ cells the two parents agree to within $0.05$ in the ratio to the Gaussian value. The single-parent evaluations thus self-average to within a few percent, while the capped bounds depend on the design by tens of percent.

\begin{figure*}[tp]
\centering
\includegraphics[width=\textwidth]{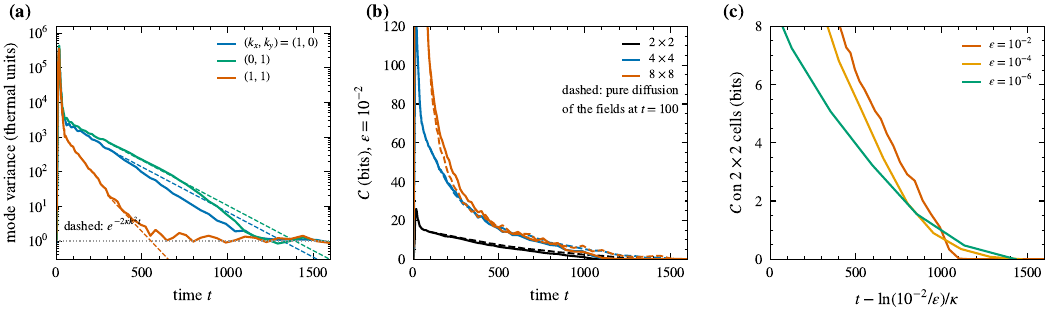}
\caption{\label{S-fig:fall}The fall. (a), (b) $\varepsilon=10^{-2}$ ($32$ realizations, up to $t=1600$). (a) Variances of the gravest Fourier modes of the coarse field, in thermal units; dashed lines decay as $e^{-2\kappa k^2t}$ from $t=300$; dotted line: thermal level. (b) $\C$ (Gaussian values) on three grids and, dashed, the same quantity for the surrogate in which the fields of $t=100$ evolve by diffusion and equilibrium noise only. (c) $\C$ on $2\times2$ cells at $\varepsilon=10^{-2}$, $10^{-4}$ and $10^{-6}$ ($32$ realizations each, up to $t=1600$, $3000$ and $4500$) against the time shifted by $\ln(10^{-2}/\varepsilon)/\kappa$, the delay set by the decay of the gravest modes.}
\end{figure*}

\paragraph*{The fall.} In the long run at $\varepsilon=10^{-2}$ the variances of the gravest Fourier modes decay exponentially once the flow has weakened (Fig.~\ref{S-fig:fall}): fits for $300\le t\le800$ give the rates $0.0077$, $0.0062$ and $0.0115$ for $(k_x,k_y)=(1,0)$, $(0,1)$ and $(1,1)$, against $2\kappa k^2=0.006$, $0.006$ and $0.012$. The horizontal mode decays faster than by diffusion alone, because a horizontal density gradient drives a weak overturning flow that flattens it. Each mode carries $\frac12\log_2$ of its variance in thermal units, so that $\C$ decreases linearly in time at the rate $(\kappa/\ln2)\sum k^2$ over the modes still above the floor, and returns to zero when the last of them reaches it. As a parameter-free check we took the coarse fields of all $32$ realizations at $t=100$ (and, separately, at $t=220$) and evolved every Fourier mode by diffusion and the equilibrium noise alone. This surrogate reproduces the data to within about one bit on $2\times2$ and $4\times4$ cells up to $t\approx550$, and on $8\times8$ cells from $t\approx300$ on; it then lags behind the data, which reach zero at $t\approx1160$--$1230$ on the three grids, while the surrogate stays above zero beyond $t=1500$; the residual buoyancy-driven flow speeds up the homogenization.

\paragraph*{Three noise strengths.} Two further runs, at $\varepsilon=10^{-4}$ (to $t=3000$) and $10^{-6}$ (to $t=4500$), each of $32$ realizations in two independent halves of $16$, test the noise dependence of the fall. Apart from a shift of the onset by $\ln(100)/\sigma\approx5$ per factor $100$ in $\varepsilon$, the macroscopic fields, and with them the residual flow, have the same statistics at every noise strength; only the thermal floor differs. For $220<t<520$, $\C$ on $2\times2$ cells falls by $0.0181\pm0.0013$, $0.0192\pm0.0008$ and $0.0194\pm0.0012$ bit per time unit at $\varepsilon=10^{-2}$, $10^{-4}$ and $10^{-6}$ (half-sample errors from $40$ replicates of $16$ realizations), against $0.0173$ for the three gravest modes. Once the residual flow has decayed, the largest of the gravest modes, $(1,0)$, decays at $0.0059$ ($\varepsilon=10^{-4}$, $1250\le t\le2340$) and $0.0060$ ($\varepsilon=10^{-6}$, $2600\le t\le3920$), the diffusive rate $2\kappa$. Since its variance in thermal units scales as $\varepsilon^{-2}$, the end of the fall should move by $\ln(100)/\kappa=1535$ per factor $100$ in $\varepsilon$. $\C$ falls below $3$, $2$ and $1$ bit at $t=790$, $890$ and $996$ for $\varepsilon=10^{-2}$, at $2237$, $2328$ and $2471$ for $10^{-4}$, and at $3701$, $3855$ and $4066$ for $10^{-6}$ (linear interpolation between output times): delays of $1447\pm37$, $1438\pm32$ and $1475\pm48$ from $10^{-2}$ to $10^{-4}$, and $1464\pm70$, $1527\pm78$ and $1595\pm104$ from $10^{-4}$ to $10^{-6}$ [Fig.~\ref{S-fig:fall}(c)]. The second set agrees with the prediction within its errors; the first is $4$--$6\%$ shorter, because at $\varepsilon=10^{-2}$ the end of the fall overlaps the residual buoyancy-driven flow, which accelerates it. Above about $2$ bits modes that decay faster than $2\kappa$, and so move by less, still contribute, and the histories coincide on the shifted time axis only near the end. $\C$ is zero from $t=1161$ at $\varepsilon=10^{-2}$ (previous output $0.02$ bit at $t=1100.5$) and at the last outputs, $t=3000$ and $4500$, of the other runs (previous outputs $0.08$ bit at $t=2818$ and $0.47$ bit at $t=4202$).

\begin{figure*}[tp]
\centering
\includegraphics{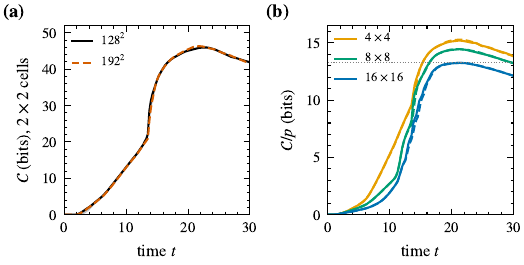}
\caption{\label{S-fig:res}Resolution test at $\varepsilon=10^{-4}$: $128^2$ grid points (solid) against $192^2$ points (dashed) with $\varepsilon$ rescaled to $1.5\times10^{-4}$, which leaves the physical noise and the thermal variance $\theta$ of every cell unchanged. (a) $2\times2$ cells: Gaussian values, and for $128^2$ the band down to the nearest-neighbour estimate of the Shannon bound. (b) Gaussian values per coordinate on $4\times4$, $8\times8$ and $16\times16$ cells; dotted line: $\log_2(1/\varepsilon)$.}
\end{figure*}

\paragraph*{Resolution.} We repeated the ensemble at $\varepsilon=10^{-4}$ on $192^2$ grid points ($64$ realizations, the same time-step control) up to $t=30$, past all peaks, with $\varepsilon=1.5\times10^{-4}$: the equilibrium variance per grid point scales as the inverse area of a grid cell, so this choice leaves the physical noise and the thermal variance $\theta$ of every coarse cell unchanged. On all grids the histories agree with those on $128^2$ points (Fig.~\ref{S-fig:res}). The finer grid delays them slightly, by $0.09$--$0.17$ time units; after this shift they differ by $0.08$--$0.10$ bit per coordinate (rms over $4\le t\le30$), and by at most $0.45$ bit per coordinate, during the steepest part of the rise. The peak values differ by less than $0.5\%$: $229.0$ against $227.9$ bits on $4\times4$ cells, $910.3$ against $910.3$ on $8\times8$, $3378$ against $3377$ on $16\times16$, and $46.3$ against $46.0$ on $2\times2$ cells.

\section{Spinodal decomposition}\label{S-sm:chc}
\paragraph*{Model and numerical method.} We integrate the Cahn--Hilliard--Cook equation~\cite{CahnHilliard1958,Cook1970}
\begin{equation}
\partial_t\phi=\nabla^2\bigl(\phi^3-\phi-\nabla^2\phi\bigr)+\varepsilon\sqrt2\,\nabla\cdot\bm\eta
\end{equation}
on a periodic $N\times N$ grid with unit spacing, $N=64$, where $\bm\eta$ is a pair of independent space--time white noises. With this normalization the linear reference $\partial_t\phi=\nabla^2\phi+\varepsilon\sqrt2\,\nabla\cdot\bm\eta$ has equilibrium variance $\varepsilon^2$ per grid point, and we use $\theta=\varepsilon^2/\ell^2$ for cells of $\ell\times\ell$ points, as for the Rayleigh--Taylor flow. Inside a domain the free-energy curvature is $f''(\pm1)=2$, which halves the long-wavelength equilibrium variance; a different fixed choice of $\theta$ shifts $\C$ by an amount per coordinate that is bounded independently of $\varepsilon$ (Sec.~\ref{S-sm:def}) and changes none of the statements below. The initial field is $\varepsilon$ times unit white noise with zero mean (a critical quench). We use a pseudo-spectral, linearly stabilized semi-implicit scheme,
\begin{equation}
\hat\phi^{n+1}_{\bm k}=\frac{(1+\Delta t\,Ak^2)\hat\phi^n_{\bm k}-\Delta t\,k^2\,\widehat{(\phi^3-\phi)}{}^n_{\bm k}+\varepsilon\sqrt{2\Delta t}\,|\bm k|\,\hat\zeta^n_{\bm k}}{1+\Delta t\,Ak^2+\Delta t\,k^4},
\end{equation}
with $A=2$, $\zeta^n$ unit white noise, and $\Delta t=0.1$ for $t<120$, $0.25$ for $t<600$ and $0.5$ afterwards, the same for all $\varepsilon$. The mean of $\phi$ is conserved exactly. For each $\varepsilon\in\{10^{-2},10^{-4},10^{-6},10^{-8}\}$ we integrate $256$ realizations up to $t=3000$ and store cell averages on $16\times16$ cells ($4\times4$ points) at every unit of time up to $t=150$ and at $60$ logarithmically spaced times afterwards; coarser grids are obtained by aggregation. Each ensemble of $256$ realizations takes about $20$ minutes on one CPU core.

\paragraph*{Estimators.} The ensemble is statistically invariant under lattice translations, so on an $n\times n$ grid the covariance of the cell averages is diagonal in the discrete Fourier modes $\bm q$ of that grid, with eigenvalues $\mu_{\bm q}=\E|\hat Y_{\bm q}|^2/(n^2\theta)$ (one real degree of freedom per $\bm q$; the mean, $\bm q=0$, keeps its initial thermal variance). The Gaussian value is Eq.~\eqref{eq:wf} of the Letter with these $\mu_{\bm q}$, estimated from the $256$ realizations; it is a functional of the structure factor (end of this section). On $2\times2$ cells we also estimate the Shannon lower bound of the three contrasts with the nearest-neighbour estimator ($k=3$, after whitening), averaged over the $16$ translations of the block grid, as for the Rayleigh--Taylor flow. The two differ by a median of $0.06$--$0.08$ bit and by at most $0.22$ bit over the whole history at every $\varepsilon$, so on $2\times2$ cells $\C$ is known throughout.

\paragraph*{Weak-noise limit.} Linearized about $\phi=0$ the modes evolve independently, and the scheme gives the exact recursion
\begin{equation}
v_{\bm k}\mapsto g_{\bm k}^2v_{\bm k}+\frac{2\Delta t\,k^2}{d_{\bm k}^2},\qquad g_{\bm k}=\frac{1+\Delta t\,(A+1)k^2}{d_{\bm k}},\quad d_{\bm k}=1+\Delta t\,Ak^2+\Delta t\,k^4,
\end{equation}
for the variance $v_{\bm k}$ of $\hat\phi_{\bm k}$ in units of $\varepsilon^2N^2$, with $v_{\bm k}(0)=1$. Averaging over a cell multiplies a mode by the box filter $h_\ell(\bm k)=\prod_{\alpha=x,y}\sin(k_\alpha\ell/2)/[\ell\sin(k_\alpha/2)]$ and aliases $\bm k$ onto $\bm q\equiv\bm k$ mod $n$, so that $\mu^{\rm lin}_{\bm q}=\sum_{\bm k\equiv\bm q}|h_\ell(\bm k)|^2v_{\bm k}$; white noise of variance $\varepsilon^2$ per point gives $\mu^{\rm lin}_{\bm q}=1$. This is Theorem~2 for the discretized dynamics, with no adjustable parameter. The continuum growth rate of the amplitude is $\sigma(k)=k^2(1-k^2)$, maximal, $1/4$, at $k^2=1/2$.

\begin{figure*}[tp]
\centering
\includegraphics[width=\textwidth]{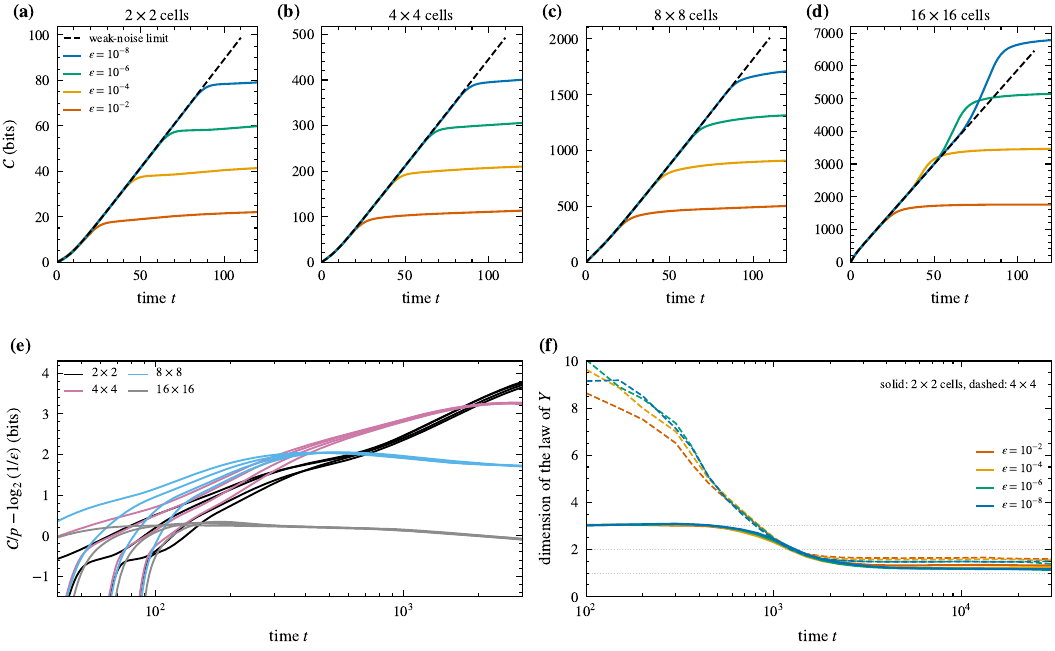}
\caption{\label{S-fig:chc}Spinodal decomposition: Gaussian values of $\C$ for the four noise strengths on (a) $2\times2$, (b) $4\times4$, (c) $8\times8$ and (d) $16\times16$ cells, and the weak-noise limit (dashed). In (a) the bands extend down to the nearest-neighbour estimate of the Shannon bound. (e) $\C/p-\log_2(1/\varepsilon)$ on the four grids after saturation; the four curves of each color are the four noise strengths (Gaussian values, within $0.25$ bit of the Shannon bound on $2\times2$ cells and upper bounds on finer grids). (f) Box of side $32$, grid spacing $1/2$: maximum-likelihood dimension of the law of the cell averages on the scale of the nearest neighbours, on $2\times2$ (solid) and $4\times4$ cells (dashed).}
\end{figure*}

\paragraph*{Rise.} Figure~\ref{S-fig:chc} shows the Gaussian values on all grids together with the weak-noise limit. Until they leave it, the ensembles follow the limit to within $0.11$, $0.13$, $0.22$ and $0.36$ bit per coordinate on $2\times2$ cells at $\varepsilon=10^{-2}$, $10^{-4}$, $10^{-6}$ and $10^{-8}$, and to within $0.05$--$0.36$, $0.05$--$0.37$ and $0.06$--$0.20$ bit per coordinate on $4\times4$, $8\times8$ and $16\times16$ cells (relative deviations below $3\%$ where $\C>10$ bits, except $3.8\%$ and $5.6\%$ on $4\times4$ cells at $\varepsilon=10^{-4}$ and $10^{-6}$). They leave it, by more than $0.5$ bit or $2\%$, at $t=19$, $44$, $66$ and $89$ on $2\times2$ cells and at $t=20$, $44$, $68$ and $92$ on $8\times8$ cells, i.e.\ $23$--$24$ time units later per factor $100$ in $\varepsilon$, an effective rate $\ln100/23.5\approx0.20$. On $4\times4$ cells the same criterion gives $t=19$, $44$ and $89$ at $\varepsilon=10^{-2}$, $10^{-4}$ and $10^{-8}$; at $10^{-6}$ the ensemble lies a constant $0.6$ bit ($0.04$ bit per coordinate) below the limit from the start, a sampling fluctuation of the initial noise, and the relative criterion alone ($2\%$, $t\ge10$) gives $t=66$. With a threshold of $0.1$ bit per coordinate instead, the departures move by up to $5$ time units, and their spacing is $21$--$24$ time units per factor $100$ on $2\times2$ to $8\times8$ cells and $14$--$18$ on $16\times16$ cells; at departure $\C/p$ lies $1$--$2.6$ bits below $\log_2(1/\varepsilon)$. On $16\times16$ cells they leave earlier ($t=20$, $39$, $54$ and $70$), as in the Rayleigh--Taylor flow, because coordinates not excited linearly are driven at second order. The slope of the weak-noise limit for $20\le t\le60$ is $0.31$, $0.31$, $0.29$ and $0.23$ bit per coordinate and time unit on the four grids, below $\sigma_{\max}/\ln2=0.36$, which it approaches as the band of amplified modes narrows.

\paragraph*{After saturation.} For $t\ge300$ the four noise strengths give the same $c_n(t)=\C/p-\log_2(1/\varepsilon)$ [Fig.~\ref{S-fig:chc}(e)] to within $0.14$, $0.13$, $0.05$ and $0.02$ bit (rms; maxima $0.28$, $0.35$, $0.14$ and $0.03$ bit) on $2\times2$, $4\times4$, $8\times8$ and $16\times16$ cells. On $2\times2$ cells $c_2$ grows from $1.3$--$1.6$ bits at $t=300$ to $3.7$--$3.8$ bits at $t=3000$, and on $4\times4$ cells $c_4$ from $1.6$--$2.0$ to $3.2$--$3.3$ bits, while the characteristic domain size $2\pi/\langle k\rangle_S$, computed from the structure factor, grows from $15$ at $t=150$ to $42$ at $t=2300$. The cell averages vary more and more between realizations as fewer and larger domains share a cell, and no relaxation removes this variation: the positions of the domains are set by the amplified noise and are not erased. On $8\times8$ cells $c_8$ reaches $2.04$ near $t=500$ and decreases to $1.7$ by $t=3000$, and on $16\times16$ cells $c_{16}$ decreases from $0.25$ near $t=200$ to $-0.09$. These are Gaussian upper bounds. We expect $\C$ itself to decrease faster on these grids: a cell inside a domain carries about one bit, the sign of the order parameter, and only cells crossed by an interface carry $\log_2(1/\varepsilon)$ bits, and their number decreases as $1/L(t)$. The maximum-likelihood dimension of the law of $Y$ on the scale of the nearest neighbours~\cite{LevinaBickel} (inverse local estimates averaged over points, estimates averaged over $k=5$--$20$ neighbours) supports this: on $2\times2$ cells it stays between $2.95$ and $3.04$, the full $p=3$, while on $4\times4$ cells it falls from $10.5$--$10.9$ at $t=150$--$300$ to $9.6$--$10.0$ at $t\approx1000$ and $7.6$--$8.2$ at $t=3000$. With $256$ samples in $15$ dimensions the estimator is biased low, so only the decrease is significant. In the box of side $32$ (below), where coarsening ends by $t\approx2000$, the dimension on $2\times2$ cells stays at $2.98$--$3.09$ up to $t=450$ and falls to $1.7$--$1.8$ at $t\approx1500$ and $1.1$--$1.3$ at $t=3\times10^4$, and on $4\times4$ and $8\times8$ cells to $1.4$--$1.6$ and $1.5$--$1.7$ [Fig.~\ref{S-fig:chc}(f)]: on the scale of the nearest neighbours the realizations collapse onto the few collective coordinates of their final states.

\paragraph*{Final state: prediction.} The runs above end at $t=3000$, in the middle of coarsening. On the periodic square coarsening ends in straight stripes or in a single droplet, at random positions, and the cell averages then depend on these positions only, up to thermal fluctuations and relaxing undulations of the interfaces. Proposition~\ref{S-prop:dim} applies with $S_\varepsilon$ the coarse contrasts of the noise-free final state that has the collective coordinates of the realization: assumption (i) holds with $d$ the number of collective coordinates that enter the contrasts, and assumption (ii) requires that the residual has thermal size, which holds once the undulations have relaxed (checked below). On $2\times2$ cells a straight pattern with wave vector $(p,q)$, in units of $2\pi/32$, feeds the contrast $c_A$ (left minus right half) only through its Fourier modes $({\rm odd},0)$, $c_B$ (lower minus upper) through $(0,{\rm odd})$ and $c_C$ (diagonal) through $({\rm odd},{\rm odd})$. A single axial stripe, $(1,0)$ or $(0,1)$, therefore enters one contrast, and so do stripes with $p$ and $q$ odd, such as diagonal stripes, through $c_C$: $d=1$. Two parallel axial stripes, $(2,0)$ or $(0,2)$, would produce no contrast if equally spaced, but their spacing freezes at an unequal value, since they interact only through the exponential tails of their profiles, and the asymmetry feeds $c_A$ or $c_B$: $d=1$. Straight stripes with $(p,q)=(1,2)$ or $(2,1)$ feed no contrast at all: $d=0$. A droplet enters all three contrasts through its two coordinates: $d=2$. Hence $\C=d\log_2(1/\varepsilon)+O(1)$ within each class of final states, and over all realizations the coefficient is the mean $\bar D=\sum_kP_kd_k$. A Gaussian description cannot see this: the covariance of the contrasts over the realizations has three macroscopic eigenvalues, so the Gaussian value keeps growing as $3\log_2(1/\varepsilon)$.

\paragraph*{Lattice pinning.} On the grid of unit spacing used above the interface, of width $\sqrt2$, spans little more than one grid point, and straight interfaces feel a Peierls potential. In noiseless runs a flat axial interface started at $x=8.3$ or $8.1$ drifts to the bond centre $x=8.5$, to within $6\times10^{-4}$ and $3\times10^{-3}$ at $t=10^4$ and within $10^{-5}$ at $t=2\times10^4$; in the linear regime the offset decays as $e^{-\gamma t}$ with $\gamma=5.6\times10^{-4}$ at $\Delta t=2$. Pinning makes the final law of axial stripes discrete, $d=0$, and we use this as a control below. On a grid of spacing $h=1/2$ the drift stays below $2\times10^{-5}$ over $2\times10^4$ time units. During coarsening the domain size grows at $dL/dt\approx10^{-2}$, a hundred times faster than the largest drift on the unit grid, $10^{-4}$, so the runs described above are not affected.

\begin{figure*}[tp]
\centering
\includegraphics[width=\textwidth]{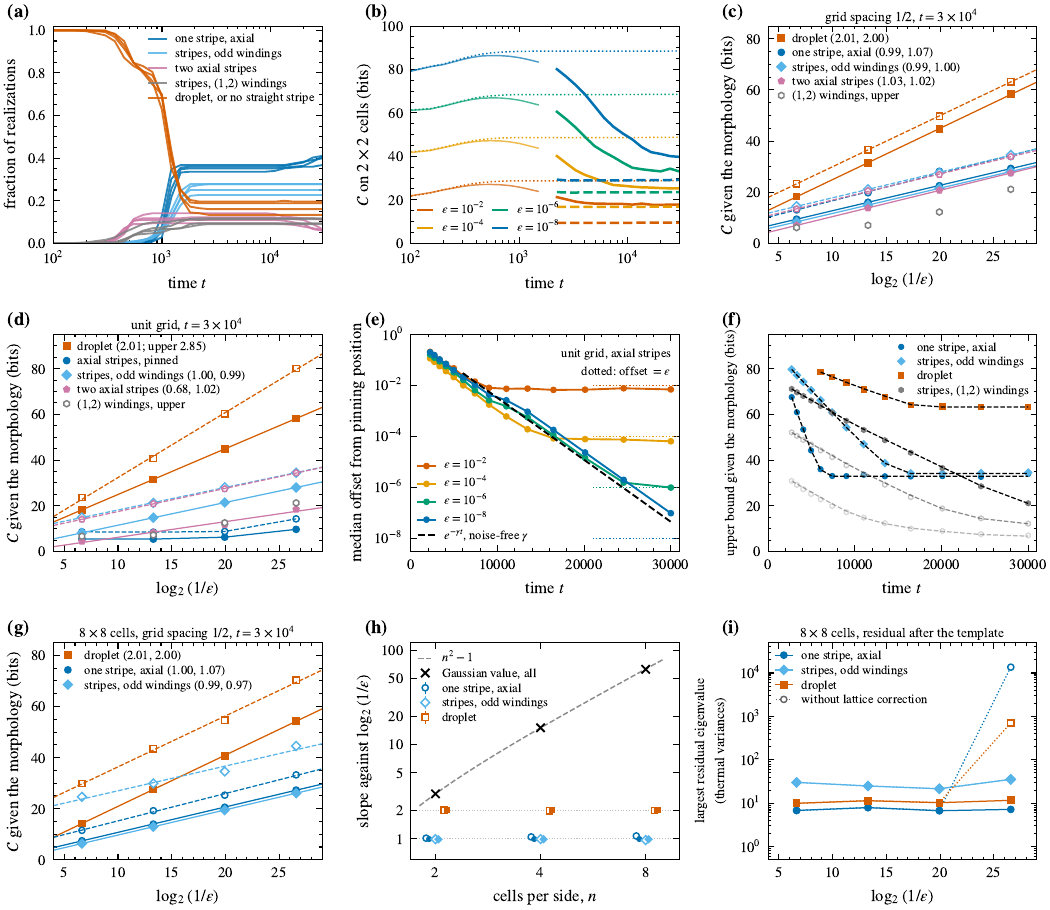}
\caption{\label{S-fig:final}Final state of spinodal decomposition (box of side $32$, $256$ realizations per noise strength). (a) Fractions of morphologies on the grid of spacing $1/2$; the four curves of each color are the four noise strengths. (b) $\C$ on $2\times2$ cells over all realizations: Gaussian value (dotted), nearest-neighbour Shannon bound up to $t=1500$ (thin), and, for $t\ge2200$, upper (solid) and lower (dashed) bounds given the morphology. (c), (d) Bounds given the morphology at $t=3\times10^4$ on the grids of spacing $1/2$ and $1$: lower (filled) and upper (open) bounds against $\log_2(1/\varepsilon)$, slopes in parentheses (lower, upper). (e) Unit grid, axial stripes: median distance of the interface positions, modulo the grid spacing, from their circular mean, which is the pinning position (the bond centre); dashed, decay at the noise-free pinning rate; dotted, a distance of $\varepsilon$. (f) Fall of the upper bounds given the morphology, grid spacing $1/2$, at $\varepsilon=10^{-8}$ (filled symbols, as in (c)) and, for $(1,2)$ windings, at $\varepsilon=10^{-6}$ and $10^{-4}$ (faded). Dashed: forward prediction from the second moments of the residual contrasts at the first point shown, evolved with the noise-free relaxation rates at the time step in use down to their equilibrium floors (the residual of $(1,2)$ windings in $c_A$ at twice the varicose rate). (g) Bounds given the morphology on $8\times8$ cells (template code with the residual covariance symmetrized over translations by whole cells, Table~\ref{S-tab:fine}): lower (filled) and upper (open), slopes in parentheses. (h) Slopes against $\log_2(1/\varepsilon)$ on $n\times n$ cells: Gaussian value of all realizations (crosses; dashed, $n^2-1$) and upper (open) and lower (filled, displaced to the right) bounds given the morphology, with half-sample errors. (i) Largest eigenvalue of the class covariance of the residual on $8\times8$ cells, in thermal variances, with (filled) and without (open, dotted) the lattice correction of the templates.}
\end{figure*}

\paragraph*{Runs.} We integrate the same equation with the same scheme in a box of side $32$ on $64^2$ points ($h=1/2$; initial noise $\varepsilon/h$ per point and noise term $\varepsilon\sqrt{2\Delta t}\,|\bm k|\,\hat\zeta_{\bm k}/h$, so that the continuum noise strength is unchanged), with $256$ realizations for each $\varepsilon$, $\Delta t=0.1$, $0.25$, $0.5$, $1$ and $2$ for $t<120$, $600$, $3000$, $10^4$ and beyond, up to $t=3\times10^4$, and store the full fields at $27$ times. The thermal variance is $\theta=\varepsilon^2/\ell^2$ with $\ell$ the physical side of a cell, $16$ on $2\times2$ cells. Each ensemble takes $45$ minutes on one CPU core. Rerunning the same seeds with the same time steps up to $t=100$ reproduces the stored fields exactly; these early outputs give the whole history in Fig.~\ref{fig:spin}(c) of the Letter. On $2\times2$ cells they leave the weak-noise limit at $t=20$, $45$, $67$ and $90$, as in the larger box. As the control we repeat the runs on $32^2$ points ($h=1$) with the same parameters and seeds of the same kind.

\paragraph*{Morphologies.} We call a final state a straight stripe pattern if more than $97\%$ of the Fourier power of the field ($\bm k\neq0$) lies on the harmonics of one direction, and record the dominant wave vector; every other state is a droplet [Fig.~\ref{S-fig:final}(a)]. At $t=3\times10^4$, pooled over the four noise strengths on the grid of spacing $1/2$, $39.6\%$ of the realizations are single axial stripes, $25.8\%$ stripes with odd $p$ and $q$ (diagonal stripes and their harmonics), $7.4\%$ two parallel axial stripes, $10.4\%$ stripes with $(1,2)$ or $(2,1)$, and $16.9\%$ droplets, each a single domain covering half of the box. The droplet fraction is $20$, $19$, $16$ and $13\%$ for $\varepsilon=10^{-2}$ to $10^{-8}$ (binomial standard error $2.4\%$), so that $\bar D=1.08$, $1.09$, $1.07$ and $1.02$. The fractions are fixed by $t\approx2000$, apart from late changes in $8$, $13$, $15$ and $10$ of the $256$ realizations for $\varepsilon=10^{-2}$ to $10^{-8}$ ($3$--$6\%$): $43$ mergers of two parallel stripes into one, two droplets that became $(1,2)$ windings and one that became diagonal stripes, the last of them between $t=2.5\times10^4$ and $3\times10^4$. On the unit grid the fractions are similar.

\paragraph*{Bounds given the morphology.} Let $K$ be the class of a realization together with its orientation and, for droplets, the sign of the droplet phase. For each class we bound $R_{Y|K=k}$ at the full distortion budget, four thermal variances over the four cells. \emph{Lower bound.} Projecting onto the $d_k$ macroscopic contrasts $Y_M$ (the contrast fed by the stripe, or $(c_A,c_B)$ of a droplet with its sign removed) can only lower the rate, so $R_{Y|k}\ge h(Y_M|k)-\frac{d_k}2\log_2(2\pi e\cdot4/d_k)$ by the Shannon lower bound, with $h$ estimated by the nearest-neighbour estimator ($k=3$) in $d_k$ dimensions, in thermal units. \emph{Upper bound.} An explicit code. Each macroscopic contrast is described by the index of its cell in a lattice of spacing $h/4$ in field units (at most $\log_2$ of the number of cells, $18$) and by its offset in the cell, quantized with step $\Delta$; we bound the entropy of the integer offset $q$ by the Gaussian bound $\frac12\log_2[2\pi e({\rm Var}\,q+\frac1{12})]$. The remaining coordinates, namely the mean, the thermal contrasts and, for droplets, the deviation of $c_C$ from the value that a noise-free droplet with the same $(c_A,c_B)$ would produce, are coded with the Gaussian code of their class covariance at the remaining distortion. The noise-free droplet is a relaxed droplet translated continuously, with a tabulated correction for the residual lattice dependence of its contrasts ($\le10^{-8}$ in field units). For pinned stripes the macroscopic contrast is instead described by the nearest of the contrasts of noise-free stripes at the lattice positions, plus a quantized offset. The step $\Delta$ is optimized over a grid. The code is valid because a test channel may use any variable jointly distributed with $Y$ (proof of Proposition~\ref{S-prop:dim}), here the class and the indices, and because the Gaussian code bounds the rate of any law with the same covariance. Over all realizations $L=\sum_kP_kh_k-\frac{\bar D}2\log_2(2\pi e\cdot4/\bar D)$, the distortion being shared optimally among the classes ($h_k$ is the entropy term of class $k$, and classes with $d_k=0$ contribute zero), and $U=H(K)+\sum_kP_kU_k$. Both are averaged over the $16$ translations of the block grid. The lower bound discards the residual coordinates, and is loose by their rate while they are macroscopic; the upper bound pays for the residuals at their current size and for the label $K$, so that once the residuals have relaxed it exceeds $\C$ by at most $H(K)$ plus the inefficiency of the scalar codes. All quantities are estimated from the $15$--$105$ members of each class; we call them bounds in this sense.

\paragraph*{Results.} At saturation, $t\approx550$, the Shannon bound on $2\times2$ cells is $27.1$, $47.2$, $66.9$ and $86.4$ bits for $\varepsilon=10^{-2}$, $10^{-4}$, $10^{-6}$ and $10^{-8}$, slope $2.98$ against $\log_2(1/\varepsilon)$. Table~\ref{S-tab:final} and Fig.~\ref{S-fig:final}(c) give the bounds given the morphology at $t=3\times10^4$. In every class with $d=1$ both bounds grow with slopes between $0.99$ and $1.07$, and for droplets with slopes $2.01$ and $2.00$, with half-sample errors of $0.005$--$0.042$ (none for the lower bound of two axial stripes: at $\varepsilon=10^{-4}$ the half samples hold too few of these states for the entropy estimate); the gap between the bounds is $3.6$--$6.8$ bits. Stripes with $(1,2)$ windings, $d=0$, have upper bounds of $6.1$ and $7.0$ bits at $\varepsilon=10^{-2}$ and $10^{-4}$; at weaker noise they have not finished relaxing (below). Over all realizations $L=9.5$, $16.9$, $23.5$ and $29.2$ bits and $U=17.7$, $25.2$, $33.0$ and $39.8$ bits [Fig.~\ref{S-fig:final}(b)], slopes $0.99$ and $1.11$ against $\bar D=1.02$--$1.09$ (mean $1.07$). The lower slope lies below the mean $\bar D$ because the droplet fraction, and with it $\bar D$, decreases towards weak noise; the upper slope exceeds it through the unrelaxed $(1,2)$ windings. The Gaussian value of all realizations is $28.8$, $48.8$, $68.6$ and $88.5$ bits, slope $3.00$. The Shannon bound at saturation exceeds $U$ at $t=3\times10^4$ by $9.3$, $22.0$, $33.9$ and $46.7$ bits. The positions of the interfaces are uniform modulo the grid spacing in every class and at every output time (Kolmogorov--Smirnov $p=0.02$--$0.98$), as they must be if no lattice pinning acts.

On the unit grid [Fig.~\ref{S-fig:final}(d)] the axial stripes are pinned. The positions of their interfaces modulo the grid spacing collect at one value, the bond centre: the median distance from the circular mean of these positions falls to $0.63\varepsilon$--$0.69\varepsilon$ at $\varepsilon=10^{-2}$ and $10^{-4}$ and to $0.97\varepsilon$ at $10^{-6}$ by $t=3\times10^4$ [Fig.~\ref{S-fig:final}(e)], and the positions are far from uniform (Kolmogorov--Smirnov $p<10^{-16}$ for $t\ge9000$). Their bounds no longer grow with $\log_2(1/\varepsilon)$: $L=5.4$, $5.4$ and $6.3$ bits and $U=8.6$, $8.5$ and $8.8$ bits for $\varepsilon=10^{-2}$, $10^{-4}$ and $10^{-6}$. At $\varepsilon=10^{-8}$ ($L=9.7$, $U=14.3$ bits) pinning is not complete at $t=3\times10^4$. Diagonal interfaces are not pinned on the time scale of the runs (positions uniform, $p=0.05$--$0.76$), and stripes with odd windings keep slopes $1.00$ and $0.99$. Two axial stripes are partly pinned: their lower slope, $0.68$, lies between the values $0$ for pinned and $1$ for free interfaces, and their upper bound, which codes the stripe positions without the lattice, keeps slope $1.02$. For droplets the lower bound keeps slope $2.01$; the upper bound is not tight on this grid (slope $2.85$) because we did not tabulate the lattice correction of the droplet template for $h=1$.

\paragraph*{Finer grids.} On $n\times n$ cells the lower bound follows from the $2\times2$ analysis. In thermal units of the finer grid, the four $2\times2$ contrasts are orthonormal projections of the $n^2$ cell averages and coincide with the contrasts in thermal units of $2\times2$ cells, so that with the budget of $n^2$ thermal variances $R_{Y|k}\ge h(Y_M|k)-\frac{d_k}2\log_2(2\pi e\,n^2/d_k)=L_2-\frac{d_k}2\log_2(n^2/4)$. For the upper bound we describe the collective coordinates themselves rather than the contrasts that they feed: the translation of a stripe, from the phase of its fundamental Fourier mode, or the two translations of a droplet, quantized with step $\delta$ in grid spacings and sent with $\log_2\lceil64/\delta\rceil$ bits each. The $n^2$ cell averages minus those of a noise-free template at the quantized shifts are then sent with the Gaussian code of their class covariance at the full budget, and $\delta$ is optimized. The final states of a class are uniformly distributed in position (see above), and the code is equivariant under translations by whole cells, so the law of the residual is invariant under these $n^2$ translations and its covariance is circulant on the $n\times n$ torus of cells. We use this symmetry: the eigenvalues are the mean powers of the two-dimensional discrete Fourier transform of the residual over the cells. Unlike the plain sample covariance, which is rank deficient when a class has fewer members than there are cells ($64$ on $8\times8$ cells), the symmetrized estimate is full rank, and its sampling bias is small. The templates are relaxed noise-free stripes, with wave vectors $(1,0)$, $(1,1)$ and $(1,-1)$, and a relaxed droplet, translated spectrally. A spectral translation is not exact on the lattice: a relaxed state translated by a fraction of the grid spacing differs from the state relaxed at that position by up to $3.0\times10^{-6}$ in the field ($1.7\times10^{-7}$ in the averages over $8\times8$ cells) for axial stripes, $5\times10^{-9}$ for diagonal stripes and $2.6\times10^{-6}$ ($1.0\times10^{-7}$) for droplets, up to $70$ thermal standard deviations of an $8\times8$ cell at $\varepsilon=10^{-8}$. We therefore relax the templates at $16$ (stripes) or $8\times8$ (droplets) equally spaced fractional positions and add the trigonometric interpolation of the differences. With this correction the largest eigenvalue of the residual covariance is at most $7.9$, $36$ and $12$ thermal variances for axial stripes, diagonal stripes and droplets, at every $\varepsilon$ on both grids, with no trend in $\varepsilon$, against $1.4\times10^4$ and $706$ without it for axial stripes and droplets at $\varepsilon=10^{-8}$ on $8\times8$ cells [Fig.~\ref{S-fig:final}(i)]: the residual stays of thermal size, as assumption (ii) of Proposition~\ref{S-prop:dim} requires. The few realizations whose morphology changed after $t=2\times10^4$ ($2$--$11$ per noise strength, late mergers that have not relaxed) are left out, and both bounds use the same members. Stripes with $(1,2)$ windings, which have not relaxed at $\varepsilon\le10^{-6}$, and two axial stripes, whose unequal spacing is a second coordinate of the template, are not treated. On $2\times2$ cells the template code reproduces the upper bounds of Table~\ref{S-tab:final} to within $1.5$ bits. On $4\times4$ and $8\times8$ cells (Table~\ref{S-tab:fine}, Fig.~\ref{S-fig:final}(g), (h)) the upper bounds grow with slopes $1.05$ and $1.07$ for axial stripes, $0.99$ and $0.97$ for odd windings (both orientations, each with its own template, plus one bit for the orientation) and $1.98$ and $2.00$ for droplets, with half-sample errors of $0.03$--$0.10$ (at most $0.01$ for the lower bounds), while the Gaussian value of all realizations grows by $15.02$ and $62.58$, close to $n^2-1$. The lower bounds have slope $d$ by construction, so on these grids the test is the upper bound. The gap between the bounds is $4$--$19$ bits and does not grow with $\log_2(1/\varepsilon)$. The plain sample covariance gives upper slopes within $0.06$ of these ($1.05$ and $1.06$, $1.01$ and $1.02$, $1.95$ on both grids).

\begin{table}[h]
\caption{\label{S-tab:final}Bounds on $\C$ (bits) on $2\times2$ cells given the morphology at $t=3\times10^4$, grid spacing $1/2$: lower/upper bound for $\varepsilon=10^{-2}$, $10^{-4}$, $10^{-6}$, $10^{-8}$, and least-squares slopes against $\log_2(1/\varepsilon)$.}
\begin{ruledtabular}
\begin{tabular}{lccccc}
class ($d$) & $10^{-2}$ & $10^{-4}$ & $10^{-6}$ & $10^{-8}$ & slopes\\
\hline
one axial stripe (1) & 9.4/13.0 & 16.0/19.8 & 22.5/28.1 & 29.3/33.9 & 0.99/1.07\\
odd windings (1) & 8.3/14.5 & 15.0/21.1 & 21.5/27.6 & 28.1/34.6 & 0.99/1.00\\
two axial stripes (1) & 7.0/13.4 & 13.7/20.5 & 20.7/26.9 & 27.4/33.9 & 1.03/1.02\\
droplet (2) & 18.2/23.2 & 31.5/36.6 & 44.7/49.8 & 58.3/63.2 & 2.01/2.00\\
\end{tabular}
\end{ruledtabular}
\end{table}

\begin{table}[h]
\caption{\label{S-tab:fine}Bounds on $\C$ (bits) given the morphology at $t=3\times10^4$ on $n\times n$ cells, grid spacing $1/2$: lower bound by projection and upper bound by the template code, for $\varepsilon=10^{-2}$, $10^{-4}$, $10^{-6}$, $10^{-8}$, and least-squares slopes against $\log_2(1/\varepsilon)$; late mergers left out. Half-sample errors of the slopes: at most $0.01$ (lower) and $0.03$--$0.10$ (upper). Last row of each grid: Gaussian value of all realizations.}
\begin{ruledtabular}
\begin{tabular}{lccccc}
class ($d$) & $10^{-2}$ & $10^{-4}$ & $10^{-6}$ & $10^{-8}$ & slopes\\
\hline
\multicolumn{6}{l}{$2\times2$ cells}\\
\quad one axial stripe (1) & 9.4/13.2 & 16.0/20.0 & 22.6/26.7 & 29.3/33.4 & 1.00/1.02\\
\quad odd windings (1) & 8.3/15.4 & 15.0/21.6 & 21.5/28.1 & 28.1/35.2 & 0.99/0.99\\
\quad droplet (2) & 18.2/23.1 & 31.5/36.2 & 44.7/49.8 & 58.3/63.0 & 2.01/2.01\\
\quad Gaussian value, all & 28.8 & 48.8 & 68.6 & 88.5 & 3.00\\
\multicolumn{6}{l}{$4\times4$ cells}\\
\quad one axial stripe (1) & 8.4/17.0 & 15.0/24.5 & 21.6/31.0 & 28.3/38.1 & 1.00/1.05\\
\quad odd windings (1) & 7.3/26.0 & 14.0/31.5 & 20.5/37.9 & 27.1/45.8 & 0.99/0.99\\
\quad droplet (2) & 16.2/34.3 & 29.5/47.0 & 42.7/59.8 & 56.3/73.9 & 2.01/1.98\\
\quad Gaussian value, all & 126.1 & 225.4 & 325.6 & 425.4 & 15.02\\
\multicolumn{6}{l}{$8\times8$ cells}\\
\quad one axial stripe (1) & 7.4/11.5 & 14.0/19.2 & 20.6/25.3 & 27.3/33.2 & 1.00/1.07\\
\quad odd windings (1) & 6.3/24.6 & 13.0/29.9 & 19.5/34.6 & 26.1/44.5 & 0.99/0.97\\
\quad droplet (2) & 14.2/29.9 & 27.5/43.4 & 40.7/54.6 & 54.3/70.3 & 2.01/2.00\\
\quad Gaussian value, all & 372.5 & 791.2 & 1204.0 & 1620.9 & 62.58\\
\end{tabular}
\end{ruledtabular}
\end{table}

\paragraph*{Timing of the fall.} The fractions of the classes are fixed by $t\approx2000$, but the upper bounds keep falling, the longer the weaker the noise [Fig.~\ref{S-fig:final}(b)]. When the morphology is fixed, the interfaces still carry undulations of macroscopic amplitude left by the last coarsening events, and these relax at the rates of the slowest linear modes of the final state. In the sharp-interface limit these modes obey the Mullins--Sekerka problem~\cite{Pego1989}; since the interface width is not small compared with the box at this size, we measured the rates directly, in noise-free runs of the same scheme started from small perturbations of relaxed stripes and droplets, as the late-time decay rate of each residual contrast. At $\Delta t=0.5$ the two residual contrasts of one axial stripe decay at $\omega=3.57\times10^{-3}$, fed by the undulation with one wavelength along the interface in which the two interfaces move in antiphase (varicose), and $4.44\times10^{-3}$, in phase (zigzag). For odd windings the two residuals are degenerate by the reflection $x\leftrightarrow y$, $\omega=1.52\times10^{-3}$; for $(1,2)$ windings the varicose and zigzag residuals, in $c_B$ ($c_A$ for $(2,1)$) and $c_C$, decay at $3.12\times10^{-4}$ and $7.02\times10^{-4}$; for droplets the slowest shape mode, an elongation along an axis, has $\omega=1.12\times10^{-3}$ and the diagonal elongation $1.40\times10^{-3}$. The stabilized scheme relaxes these modes more slowly at larger time steps, by $7$--$12\%$ at $\Delta t=1$ and $18$--$29\%$ at $\Delta t=2$ for stripes; noise-free stationary states do not depend on $\Delta t$, and we use the rates at the time step in use. The thermal fluctuations about them do depend on $\Delta t$: with $A=f''(\pm1)$ the linearized step inside a phase is backward Euler, which reduces the stationary variance of a mode by the factor $1+\Delta t\,k^2(2+k^2)/2$, mostly at large $k$ (\texttt{chc/cfloor\_dt.py}). Restarting the stored states at $t=3\times10^4$ for $200$ time units with $\Delta t=0.25$ and $0.1$ instead of $2$ (\texttt{chc/dtcheck}) leaves the lower bounds unchanged (to $0.02$ bit) and raises the upper bounds over all realizations by $0.06$--$0.56$ bit (by $-0.15$ to $0.69$ bit in single classes); the slopes change by at most $0.02$ ($0.03$ for the unrelaxed $(1,2)$ windings). For $(1,2)$ windings the third contrast, $c_A$ ($c_B$ for $(2,1)$), is fed at second order: the square of the varicose undulation has two wavelengths along the interface and the symmetry of the modes that feed $c_A$, so this residual decays at twice the varicose rate. In noise-free runs started from the varicose mode alone $c_A$ decays at $6.23\times10^{-4}$, twice the varicose rate to within $0.2\%$, while the linear mode that feeds $c_A$ directly decays at $1.60\times10^{-3}$; in the runs at $\varepsilon=10^{-8}$ the second moment of the residual in $c_A$ decays at $5.14\times10^{-4}$ in amplitude for $1.1\le t/10^4\le2$, against $2\omega_{\rm v}=5.13\times10^{-4}$ at $\Delta t=2$. With these rates Eq.~\eqref{eq:rate} of the Letter predicts the whole fall. We evolve the second moment of each residual contrast from its value at $t_a=2714$ ($6046$ for droplets, once faster shape modes have decayed) exponentially at twice its noise-free rate, down to its equilibrium floor (the second moment at $\varepsilon=10^{-2}$ for $t\ge1.6\times10^4$, $3$--$57$ thermal variances, set by thermal undulations of the interfaces), and evaluate the Gaussian code on the result. The predicted falls follow the measured ones to within $0.9$ bit for every class and noise strength, over falls of up to $43$ bits, as long as the class keeps its members [Fig.~\ref{S-fig:final}(f)]; once late mergers change the membership of a class the two differ by up to $4.3$ bits; over the part of the fall that lies more than $6$ bits above the final value the measured and predicted falls agree to within $0.6\%$ for stripes (ratios $0.994$--$1.005$). Before $t\approx6000$ the droplet residual decays $1.1$--$1.8$ times faster than the slowest shape mode, while faster shape modes die out. On the unit grid the median offset of pinned stripes decays at $\gamma=5.55\times10^{-4}$ ($1.3\le t/10^4\le3$, $\varepsilon=10^{-8}$), the noise-free pinning rate at the same time step [Fig.~\ref{S-fig:final}(e)]. Every factor of $100$ in $\varepsilon$ adds $\ln100/\omega$ of the slowest mode, at the time steps in use, to the duration of the fall: $1300$--$1700$ time units for axial stripes, $3000$--$3900$ for odd windings, $4100$--$5100$ for droplets and $1.5$--$1.8\times10^4$ for $(1,2)$ windings, which is why the latter have not finished relaxing at $\varepsilon\le10^{-6}$.

\begin{figure*}[tp]
\centering
\includegraphics[width=\textwidth]{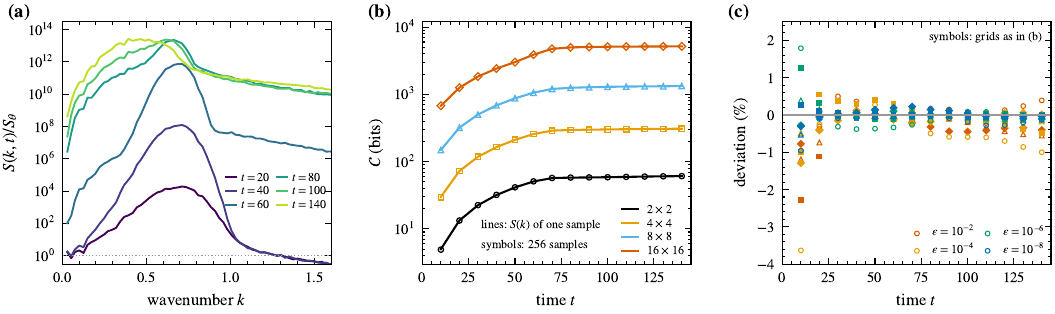}
\caption{\label{S-fig:sk}Complexity of spinodal decomposition from the structure factor of a single sample. (a) Radially averaged structure factor of one realization on $256^2$ points, $\varepsilon=10^{-6}$, in units of its thermal level; dotted: thermal level. (b) Gaussian value of $\C$ for the box of $64^2$ points computed from the structure factor of the single sample, Eq.~(\ref{S-eq:sk}) (lines), and from the full covariance of the $256$-member ensemble (symbols), on four grids, $\varepsilon=10^{-6}$. (c) Relative deviation of the two for all four noise strengths and grids (symbols as in (b); open and filled alternate between grids).}
\end{figure*}

\paragraph*{Structure factor.}\label{S-sm:sk} For a statistically homogeneous field the covariance of the cell averages is diagonal in the coarse Fourier modes, and by the aliasing relation above
\begin{equation}
\mu_{\bm q}=\sum_{\bm k\equiv\bm q}|h_\ell(\bm k)|^2\,\frac{S(\bm k)}{S_\theta},\qquad S(\bm k)=\frac{\E|\hat\phi_{\bm k}|^2}{N^2},
\label{S-eq:sk}
\end{equation}
with $S_\theta=\varepsilon^2$ the structure factor of the thermal reference. The Gaussian value is therefore a functional of the structure factor alone. It equals $\C$ while the law of $Y$ is Gaussian, during the rise, and bounds $\C$ from above afterwards. $S$ is a spectral density, estimated in one large sample by averaging over the wave vectors of a shell; the ensemble is not needed. We integrated one realization per noise strength on $256^2$ points, with the scheme and time steps above and other seeds, estimated $S(|\bm k|)$ from the single field by averaging $|\hat\phi_{\bm k}|^2/N^2$ over shells of unit width in $|\bm k|N/2\pi$, interpolated $\ln S$ linearly in $|\bm k|$ between the mean wave numbers of the shells, and evaluated Eq.~\eqref{S-eq:sk} at the wave vectors of the box of $64^2$ points ($\mu_{\bm 0}=1$, the conserved mean). For $20\le t\le140$, through the rise and saturation, the Gaussian values so obtained agree with those of the $256$-member ensemble of $64^2$ boxes to within $1.1\%$ on every grid from $2\times2$ to $16\times16$ cells and at all four noise strengths, i.e.\ to within $0.4$ bit on $2\times2$ cells (Fig.~\ref{S-fig:sk}); at $t=10$, where the values are a few bits, the deviation reaches $3.6\%$. Without interpolation, assigning to each wave vector the value of its own shell, the largest deviation is $1.4\%$. Shells of unit width on the $64^2$ grid itself are coarser: radially averaging the ensemble structure factor of the $64^2$ boxes in this way gives deviations of up to $2.5\%$ (interpolated) and $2.9\%$ (own shell) on $16\times16$ cells during the rise, where $S$ changes by large factors within a shell. The rise of $\C$ is thus measurable by small-angle scattering on a single sample, with $S_\theta$ the thermal level of the structure factor.

\clearpage

\end{document}